\documentclass[12pt, a4paper]{article}

\usepackage[utf8]{inputenc}
\usepackage[T1]{fontenc}
\usepackage{lmodern}
\usepackage[margin=2.5cm]{geometry}
\usepackage{graphicx}
\usepackage{booktabs}
\usepackage{longtable}
\usepackage{csvsimple}
\usepackage{hyperref}
\usepackage{natbib}
\usepackage{amsmath}
\usepackage{xcolor}
\usepackage{float}
\usepackage{caption}
\usepackage{subcaption}
\usepackage{enumitem}
\usepackage{setspace}
\usepackage{pdflscape}
\usepackage{array}
\usepackage{multirow}

\hypersetup{
    colorlinks=true,
    linkcolor=blue!60!black,
    citecolor=green!50!black,
    urlcolor=blue!70!black
}

\title{%
    \textbf{Population-Climate Exposure at Kilometre-Scale Resolution:\\
    A Multi-Hazard Geospatial Proxy Analysis of Nigeria}\\[0.5em]
    \large\normalfont Working Paper
}

\author{
    Richard Oduntan\\
    Hamoye Foundation / OpenHamoye Project\\
    \texttt{richard@hamoye.org}\\[0.3em]
    \small Correspondence: \texttt{research@hamoye.org}
}

\date{2026}

\begin{document}

\maketitle
\thispagestyle{empty}

\begin{center}
\small\itshape
For correspondence regarding OpenHamoye data, reproducibility assets, or future data
access, contact \texttt{research@hamoye.org}.
\end{center}

\begin{abstract}
% 01_abstract.tex --- public-facing, ASCII-safe
Climate adaptation planning in data-scarce environments requires high-resolution evidence on
where population concentration intersects environmental hazard exposure. This paper develops a
reproducible kilometre-scale geospatial proxy framework for mapping population-climate exposure
across Nigeria. The framework combines WorldPop gridded population estimates, land-cover
fractions from Copernicus and ESA WorldCover, VIIRS Black Marble night-time lights, Google Open
Buildings footprints (present in 479,088 building-positive cells nationally), GRID3 health
(46,146) and school (204,513) facility points, and OpenStreetMap-derived infrastructure context
to construct flood susceptibility, heat exposure, drainage stress, coastal vulnerability, and a
Compound Hazard Burden Score (HBS). Applied to Nigeria's 762,751-cell analytical grid, the
framework computes hazard-proxy scores for 761,359 cells, representing 99.82\% national coverage.
The results identify 3,937 high-severity flood-susceptibility cells, 1,144 high-severity
heat-exposure cells, and 23,677 moderate compound-hazard-burden cells. Lagos records the highest
state-level HBS (0.136), followed by Rivers (0.117) and Bayelsa (0.108), while population-filtered
exposure hotspots concentrate in dense Lagos urban cells where heat and drainage proxies overlap
with very high modelled population density (cell~87671: HBS 0.234, heat proxy 0.580, WorldPop
density 71,292/km\textsuperscript{2}). The analysis also distinguishes a southern coastal and
deltaic regime, dominated by compound flood-drainage-heat exposure, from a northern arid and
semi-arid regime where heat exposure is the primary driver. GRID3 facility points provide
facility point-presence context only. All outputs are proxy-based screening signals for
climate-risk intelligence and adaptation prioritisation; they do not measure observed flood depth
or return period, land-surface temperature, drainage engineering capacity, coastal inundation,
facility access or service adequacy, or official disaster-risk designation.

\end{abstract}


\newpage
\tableofcontents
\newpage

% ── Body ──────────────────────────────────────────────────────────────────────
\section{Introduction}
\label{sec:introduction}

Climate change is a major adaptation challenge for developing nations, yet the spatial
intelligence needed to guide adaptation remains scarce at the resolutions that matter for
planning \citep{ipcc2022wgii}. In sub-Saharan Africa, where a large share of the urban
population lives in informal or underserved settlements \citep{unhabitat2022},
understanding \emph{where} population pressure intersects environmental hazard is a
prerequisite for effective intervention. This intersection---population-climate
exposure---helps indicate who is exposed, how severely, and where screening for adaptation
investment may be prioritised.

Nigeria, Africa's most populous nation with a WorldPop-derived population of approximately
254 million distributed across a 762,751-cell kilometre-scale analytical grid, exemplifies this
challenge. Its geography spans arid savannahs in the north, dense tropical forests in the south,
a deltaic coastline exposed to sea-level rise, and inland floodplains along the Niger--Benue
confluence. Rapid urbanisation---Lagos alone has a modelled population of over 26 million---adds
environmental stress through impervious-surface expansion, wetland encroachment, and
infrastructure stress.

Despite Nigeria's exposure, nationally consistent, cell-level analysis linking population
density to environmental hazard proxies has been limited in the literature. Existing studies
either focus on single cities \citep{adelekan2010vulnerability}, single hazards
\citep{nkwunonwo2016flooding}, or coarse administrative aggregations that mask within-state
variation \citep{okereke2021climate}.

This paper addresses that gap with a nationally consistent population-climate exposure analysis
at kilometre-scale resolution across all 36 states and the Federal Capital Territory (FCT). We
combine land-cover fractions, VIIRS night-time-light radiance, and Copernicus wetness context
with population, building, infrastructure, facility point-presence, and administrative context
layers into a unified, reproducible exposure surface. To our knowledge, this is among the first
nationally consistent, kilometre-scale, multi-hazard proxy exposure analyses for Nigeria using
public geospatial inputs.

This paper makes four contributions:

\begin{enumerate}[label=(\roman*)]
    \item \textbf{National cell-level exposure screening:} a reproducible kilometre-scale
          population-climate exposure inventory across Nigeria.
    \item \textbf{Multi-hazard proxy construction:} transparent flood susceptibility, heat
          exposure, drainage stress, coastal vulnerability, and Compound Hazard Burden Score
          (HBS) indicators derived from open geospatial data.
    \item \textbf{Human exposure filtering:} separation of physical hazard-proxy hotspots from
          populated, built-up exposure hotspots.
    \item \textbf{Multi-scale aggregation:} state, LGA, metro, corridor, and cell-level summaries
          that preserve subnational variation and support screening for adaptation planning.
\end{enumerate}

All hazard outputs are proxy-based screening signals. They do not measure observed flood depth,
flood return period, land-surface temperature, heat mortality, drainage engineering capacity,
coastal inundation, facility access, service adequacy, or official disaster-risk designation.

The remainder of this paper is organised as follows. Section~\ref{sec:background} reviews the
literature on climate exposure assessment in Africa. Section~\ref{sec:study_context} describes
Nigeria's climate exposure landscape. Section~\ref{sec:data_sources} details the core hazard
inputs and context layers used. Section~\ref{sec:framework} presents the exposure framework.
Section~\ref{sec:results} reports empirical findings at national, state, LGA, metro, and cell
scales. Sections~\ref{sec:use_cases}--\ref{sec:discussion} discuss applications, limitations, and
implications, and Section~\ref{sec:conclusion} concludes.

\section{Background and Related Work}
\label{sec:background}

\subsection{Climate Risk Assessment Frameworks}

The IPCC Fifth Assessment Report formalized climate risk as a function of hazard,
exposure, and vulnerability \citep{ipcc2014ar5}. Exposure---the presence of people,
assets, and ecosystems in places that could be adversely affected---is the most
directly measurable component, yet remains poorly quantified at sub-national scales
in developing countries \citep{birkmann2013measuring}. The Sendai Framework for
Disaster Risk Reduction reinforced the need for granular exposure data, calling for
nationally consistent risk inventories by 2030 \citep{undrr2015sendai}.

\subsection{Population Exposure Mapping in Africa}

Gridded population datasets such as WorldPop \citep{tatem2017worldpop} and the
Global Human Settlement Layer (GHSL) \citep{pesaresi2023ghsl} have enabled
continental-scale population mapping, but their integration with hazard layers
at the cell level remains limited. Studies in East Africa have combined population
grids with flood extent maps \citep{trigg2016credibility}, but analogous work for
West Africa is sparse. In Nigeria, population--hazard analyses have focused on
Lagos flooding \citep{adelekan2010vulnerability, nkwunonwo2016flooding},
heat exposure proxy in Kano \citep{adedeji2020heat}, and coastal erosion in the Niger
Delta \citep{mmom2013vulnerability}, without a nationally unified framework.

\subsection{Proxy-Based Vulnerability Assessment}

Where direct hazard measurements (e.g., gauge-based flood depths, monitored air
quality) are unavailable, proxy indicators derived from remote sensing offer
scalable alternatives \citep{desmith2021geospatial}. Land cover composition---water
and wetland fractions---serves as a flood susceptibility proxy
\citep{schumann2018flood}. Tree cover loss correlates with urban heat island
intensity \citep{li2020urban}. Nighttime light radiance proxies economic activity
and infrastructure quality \citep{gibson2021nightlights}. Building density from
footprint datasets captures housing pressure \citep{sirko2021continental}.
Composite indices combining these proxies have been applied in South Asia
\citep{khan2020composite} but not systematically in sub-Saharan Africa.

\subsection{Infrastructure Stress as a Vulnerability Modifier}

Infrastructure stress---the deficit of roads, health facilities, and amenities
relative to population---modulates vulnerability by determining a community's
capacity to absorb and recover from climate shocks \citep{hallegatte2017unbreakable}.
OpenStreetMap-derived infrastructure density has been validated as a proxy for
service access in Africa \citep{herfort2023evolution}. The OpenHamoye platform
operationalizes this relationship by computing a normalized infrastructure stress
index for every kilometre-scale cell nationally.

\subsection{Research Gap}

No existing study provides a nationally consistent, cell-level analysis that
simultaneously captures population density, flood susceptibility proxies, heat
mitigation proxies, infrastructure stress, and housing pressure for Nigeria's
entire territory. This paper fills that gap using the OpenHamoye framework and
core hazard inputs and context layers, producing results at state, LGA, metro, corridor, and individual
cell scales.

\section{Study Context: Nigeria's Climate Exposure Challenge}
\label{sec:study_context}

Nigeria's 923,768\,km\textsuperscript{2} territory spans four climatic zones---Sahel,
Sudan Savannah, Guinea Savannah, and tropical rainforest---each with distinct hazard
profiles. Our analysis covers all 36 states and the FCT, organized into six
geopolitical zones.

\subsection{Flooding in the Niger Delta and Coastal Lowlands}

The South South zone---comprising Bayelsa, Rivers, Delta, Akwa Ibom, Cross River,
and Edo---lies predominantly within the Niger Delta, one of the world's largest
wetland systems. Bayelsa's combined water--wetland share of 0.398, consistent with the state-level exposure patterns reported in Table~\ref{tab:state_hazard},
reflects pervasive flood susceptibility proxy. Rivers State follows at 0.361. Lagos, in the
South West, exhibits a water share of 0.208 driven by its lagoon and coastal geography.
These states collectively house over 43 million people on flood-prone terrain.

\subsection{Urban Heat in Dense Cores}

Nigeria's megacities---Lagos (density 4,436/km\textsuperscript{2}), FCT
(3,008/km\textsuperscript{2}), Kano (929/km\textsuperscript{2})---concentrate
population behind impervious surfaces that amplify the urban heat island effect.
At the cell level, built-up fractions exceed 0.99 in the densest cells of Lagos
and Kano, with tree cover near zero, eliminating natural cooling.

\subsection{Drainage Stress Proxy and Surface Runoff}

High built-up fractions reduce infiltration capacity, increasing surface runoff
during intense rainfall events. Cells in Lagos with built-up shares above 0.90
and tree cover below 0.01 (see Table~\ref{tab:human_hotspots}) represent severe drainage
stress zones where precipitation cannot percolate, leading to flash flooding even
without proximity to water bodies.

\subsection{Coastal Vulnerability and Sea-Level Rise}

Lagos and the Niger Delta states face compound coastal risks: tidal flooding,
storm surges, and long-term sea-level rise. The OpenHamoye platform now computes
flood susceptibility proxy, heat exposure proxy, drainage stress proxy, and coastal vulnerability scores
nationally for 761,359 cells (99.82\% of the grid), enabling consistent hazard
comparison across all 37 states and 8 metropolitan areas.

\subsection{Infrastructure Stress Across Zones}

The national average infrastructure stress of 0.3515 (on a 0--1 scale where 1 is
maximum deficit) masks significant within-zone variation. The North East zone,
with the lowest average density (140 persons/km\textsuperscript{2}) but vast
underserved territory, faces infrastructure stress that may compound climate
vulnerability through limited evacuation routes, sparse health facilities, and
minimal early warning coverage.

\section{Data Sources}
\label{sec:data_sources}

The exposure framework draws on three core geospatial input families for hazard computation,
plus context and aggregation layers. Each layer contributes a distinct dimension of
population-climate exposure. The source datasets are WorldPop gridded population
\citep{tatem2017worldpop}, Copernicus Global Land Cover \citep{buchhorn2020copernicus} and ESA
WorldCover \citep{zanaga2021esa}, NASA VIIRS Black Marble night-time lights
\citep{roman2018nasa}, Google Open Buildings \citep{sirko2021continental}, GRID3 health and
school facility points \citep{grid3}, OpenStreetMap \citep{openstreetmap2024} and Overture Maps
\citep{overture2024}, and administrative boundaries \citep{runfola2020geoboundaries}; each
remains governed by its original licence and only derived, public-safe outputs are released
(Section~\ref{sec:availability}). Table~\ref{tab:datasets} provides the complete inventory.

\begin{table}[H]
\centering
\caption{Exposure Dataset Inventory}
\label{tab:datasets}
\small
\begin{tabular}{p{2.8cm}p{2cm}p{1.2cm}p{1.5cm}p{2.8cm}p{2.2cm}}
\toprule
\textbf{Dataset} & \textbf{Source} & \textbf{Res.} & \textbf{Epoch} & \textbf{Role} & \textbf{Status} \\
\midrule
WorldPop Population & U of Southampton & 1\,km & 2020 & Exposure weight & Used in HBS \\
Copernicus Land Cover & CGLS & 100\,m & 2019 & LC fractions & Core hazard input \\
ESA WorldCover & ESA & 10\,m & 2021 & LC fractions & Core hazard input \\
VIIRS Black Marble & NASA & 500\,m & 2023--24 & Heat proxy input & Core hazard input \\
Google Open Buildings & Google & Footprints & 2023 & Building density & Context \\
GRID3 Health Fac. & GRID3/HDX & Point & 2019--23 & Facility presence & Context \\
GRID3 Schools & GRID3/HDX & Point & 2019--23 & Facility presence & Context \\
Overture/OSM & Various & POI/Vector & 2024 & Infra./commercial & Context \\
SRTM Elevation & NASA & 30\,m & 2000 & Terrain/drainage & Future extension \\
GHSL & JRC/EC & 1\,km & 2020 & Built-up change & Validation/future \\
Admin Boundaries & GADM/NPC & Polygons & 2023 & State/LGA attrib. & Aggregation \\
\bottomrule
\end{tabular}
\end{table}

\subsection{Data Coverage}

Table~\ref{tab:coverage} distinguishes materialized cell coverage, nonzero or point-containing cells, and current role across the national grid.
All hazard indices---flood susceptibility proxy, heat exposure proxy, drainage stress proxy, coastal
vulnerability, and Compound Hazard Burden Score (HBS)---are now computed nationally for
761,359 cells (99.82\% of the 762,751-cell grid). GRID3 facility data provides
nationally complete facility point-presence context: 46,146 health facilities
across 35,569 cells (4.66\%) and 204,513 schools across 60,951 cells (7.99\%).

\begin{table}[H]
\centering
\caption{Data Layer Coverage for Hazard/Exposure Analysis}
\label{tab:coverage}
\small
\begin{tabular}{p{3cm}rrp{2.5cm}p{1.5cm}p{3cm}}
\toprule
\textbf{Layer} & \textbf{Cells} & \textbf{\%} & \textbf{Current Role} & \textbf{Conf.} & \textbf{Note} \\
\midrule
Total Grid Cells & 762,751 & 100.0 & Baseline & --- & --- \\
Population (WorldPop) & 762,301 & 99.94 & Exposure weight & High & Constrained estimates \\
LC Fractions (WorldCover) & 761,359 & 99.82 & Core hazard input & High & 7-class fractions \\
VIIRS Radiance & 761,359 & 99.82 & Core hazard input & High & Current radiance \\
Flood Suscept.\ Proxy & 761,359 & 99.82 & Derived proxy & Medium & LC-based proxy \\
Heat Exposure Proxy & 761,359 & 99.82 & Derived proxy & Medium & UHI proxy \\
Drainage Stress Proxy & 761,359 & 99.82 & Derived proxy & Medium & No DEM/precip.\ input \\
Coastal Vuln.\ Proxy & 761,359 & 99.82 & Derived proxy & Medium & 29,785 nonzero \\
HBS (Compound) & 761,359 & 99.82 & Derived composite & Medium & Weighted proxy \\
Google Open Buildings & 479,088 & 62.8 & Context & High & Building-positive cells\textsuperscript{a} \\
GRID3 Health Fac. & 35,569 & 4.66 & Point-presence & Medium & 46,146 facilities \\
GRID3 Schools & 60,951 & 7.99 & Point-presence & Medium & 204,513 facilities \\
Infra.\ Stress & 762,751 & 100.0 & Context & Medium & OSM-derived deficit \\
Housing Pressure & 762,751 & 100.0 & Context & Medium & Demand--supply proxy \\
SRTM / DEM & --- & --- & Future extension & --- & Not used in HBS \\
GHSL / Built-up Change & --- & --- & Validation/future & --- & Not used in HBS \\
Facility Access Surfaces & --- & --- & Future extension & --- & No nearest-dist.\ data \\
\bottomrule
\end{tabular}

\smallskip
\noindent\textsuperscript{a} 479,088 is the building-positive cell count, not source coverage. The layer is nationally materialized.
\end{table}

\subsection{Data Processing}

All layers are resampled or aggregated to the OpenHamoye kilometre-scale national analytical grid
(762,751 cells). Copernicus and WorldCover land cover fractions are computed per cell.
WorldPop constrained population counts are assigned to grid cells directly. Google
Open Buildings footprints are counted per cell to produce building-density context. The layer is nationally materialized; 479,088 cells contain at least one detected building (the building-positive cell share, not source coverage). GRID3 health facilities (46,146
nationally) and schools (204,513 nationally) are spatially joined to cells for
facility point-presence context. OSM features are queried within cell boundaries.
VIIRS nighttime light radiance is averaged within each cell. Hazard scores---flood
exposure, heat exposure proxy, drainage stress proxy, coastal vulnerability, and composite
Compound Hazard Burden Score (HBS)---are computed from land cover fractions, built-up share, nightlight
intensity, and tree cover deficit for all 761,359 cells with land cover data.

\section{OpenHamoye Hazard Proxy Framework}
\label{sec:framework}

The OpenHamoye exposure framework translates open geospatial layers into a
structured, multi-dimensional hazard-proxy surface. Each kilometre-scale cell receives
a vector of proxy hazard indicators, enabling analysis at any administrative
aggregation (cell, LGA, state, zone, metro, corridor). All scores are proxy-based:
they measure spatial correlates of hazard susceptibility, not calibrated hydrological,
thermal, or coastal-engineering model outputs.

\subsection{Population Density as Exposure Weight}

Population density---persons per km\textsuperscript{2}---is the primary
exposure weight. Higher density means more people are exposed per unit area
to any hazard affecting that cell. Nationally, 762,301 populated cells
exhibit a mean density of 334/km\textsuperscript{2}, with the distribution
heavily right-skewed.

\subsection{Flood Susceptibility Proxy}

The flood susceptibility proxy combines water share, wetland share, and a built-up
amplifier. The implemented formula is:

\begin{equation}
\text{Flood}_i = \min\!\bigl((\text{water}_i \times 0.5 + \text{wetland}_i \times 0.3) \times A_i,\; 1.0\bigr)
\label{eq:flood}
\end{equation}

\noindent where $A_i = 1.0 + \text{builtup}_i \times 0.5$ if $\text{builtup}_i > 0.1$, else $A_i = 1.0$.
Where Copernicus wetness context is available, flood is enhanced by up to 30\%.
This is a \textbf{land-cover-based flood susceptibility proxy}, not a hydrological
flood model.

\subsection{Heat Exposure Proxy}

The heat proxy uses built-up share, tree-cover deficit, and VIIRS nightlight
radiance as an urban heat island surrogate:

\begin{equation}
\text{Heat}_i = \text{builtup}_i \times 0.4 + \max(0, 0.3 - \text{tree}_i) \times 0.3 + \min\!\bigl(\tfrac{\text{NL}_i}{50},\, 0.3\bigr) \times 0.3
\label{eq:heat}
\end{equation}

\noindent This is a \textbf{proxy for urban heat exposure}, not a direct temperature
measurement. No ERA5, MODIS LST, or station data is used.

\subsection{Drainage Stress Proxy}

\begin{equation}
\text{Drain}_i = \text{wetland}_i \times 0.4 + \text{water}_i \times 0.2 + \text{builtup}_i \times 0.3 - (\text{tree}_i + \text{grass}_i) \times 0.1
\label{eq:drain}
\end{equation}

\noindent Clamped to [0, 1]. No slope, DEM, or precipitation inputs are used.
National max is 0.400.

\subsection{Coastal Vulnerability Proxy}

\begin{equation}
\text{Coastal}_i = \text{water}_i \times 0.4 + \text{wetland}_i \times 0.3 + \text{builtup}_i \times 0.3 - \text{tree}_i \times 0.3
\label{eq:coastal}
\end{equation}

\noindent Inland cells (water $< 0.05$ and wetland $< 0.05$) return 0. Of 761,359
scored cells, 29,785 have nonzero coastal scores.

\subsection{Compound Hazard Burden Score}

\begin{equation}
\text{HBS}_i = 0.30 \times \text{Flood}_i + 0.20 \times \text{Drain}_i + 0.20 \times \text{Coastal}_i + 0.30 \times \text{Heat}_i
\label{eq:hbs}
\end{equation}

\noindent Throughout this paper we use the label \textbf{Compound Hazard Burden Score (HBS)}:
a higher HBS indicates \textbf{greater hazard concern}, not greater resilience. Range:
0.000--0.369. (The corresponding internal implementation field name is documented in the
reproducibility materials; Section~\ref{sec:availability}.)

\begin{table}[H]
\centering
\caption{Hazard Proxy Index Registry}
\label{tab:index_registry}
\small
\begin{tabular}{llr}
\toprule
\textbf{Index} & \textbf{Direction} & \textbf{Range} \\
\midrule
Flood Susceptibility Proxy & Higher = more susceptible & 0--0.65 \\
Heat Exposure Proxy & Higher = more heat burden & 0--0.58 \\
Drainage Stress Proxy & Higher = more stress & 0--0.40 \\
Coastal Vulnerability Proxy & Higher = more exposed & 0--0.40 \\
Compound Hazard Burden Score (HBS) & Higher = more concern & 0--0.37 \\
\bottomrule
\end{tabular}
\end{table}

\subsection{Human Exposure Filtering}

Water-dominated cells may score high on physical hazard proxies (open water with HBS $=$
0.369) but are not human exposure hotspots unless they also contain population and built-up
presence. We therefore flag human exposure hotspots as cells with population $> 100$, built-up
share $> 0.01$, and HBS $> 0.15$. These thresholds are heuristic and intended for screening;
they do not define an official exposed-population status.

\subsection{Facility Point-Presence Context}

GRID3 health facilities (46,146) and schools (204,513) provide \textbf{facility
point-presence context}. A cell without a facility point is not necessarily without
service access; nearest-distance and service-gap analyses are future work.

\section{Results}
\label{sec:results}

\subsection{National Hazard Exposure Profile}

The OpenHamoye hazard assessment covers 761,359 cells nationally, representing
99.82\% of the Nigerian grid. Key national hazard statistics are:

\begin{itemize}
    \item \textbf{Total cells scored:} 761,359 (99.82\% coverage)
    \item \textbf{Total (modelled) population:} 254,314,130 (WorldPop-derived)
    \item \textbf{Mean population density:} 334.13 persons/km\textsuperscript{2}
    \item \textbf{Mean Compound Hazard Burden Score (HBS):} 0.0280
    \item \textbf{Mean flood susceptibility proxy:} 0.0125
    \item \textbf{Mean heat exposure proxy:} 0.0676
    \item \textbf{Mean drainage stress proxy:} 0.0117
    \item \textbf{Health facilities:} 46,146 across 35,569 cells (4.66\%)
    \item \textbf{Schools:} 204,513 across 60,951 cells (7.99\%)
\end{itemize}

Heat exposure is the dominant hazard-proxy family nationally (mean 0.0676), followed by
flood susceptibility proxy (0.0125) and drainage stress proxy (0.0117). Coastal vulnerability is
concentrated in the Niger Delta and Lagos coastal zones. All values in this section are
proxy-based screening signals derived from open geospatial inputs; they do not measure observed
flood depth, land-surface temperature, drainage capacity, coastal inundation, or facility access.

% ──────────────────────────────────────────────────────────────────────────────
\subsection{Severity Distribution}

\begin{figure}[H]
\centering
\includegraphics[width=0.9\textwidth]{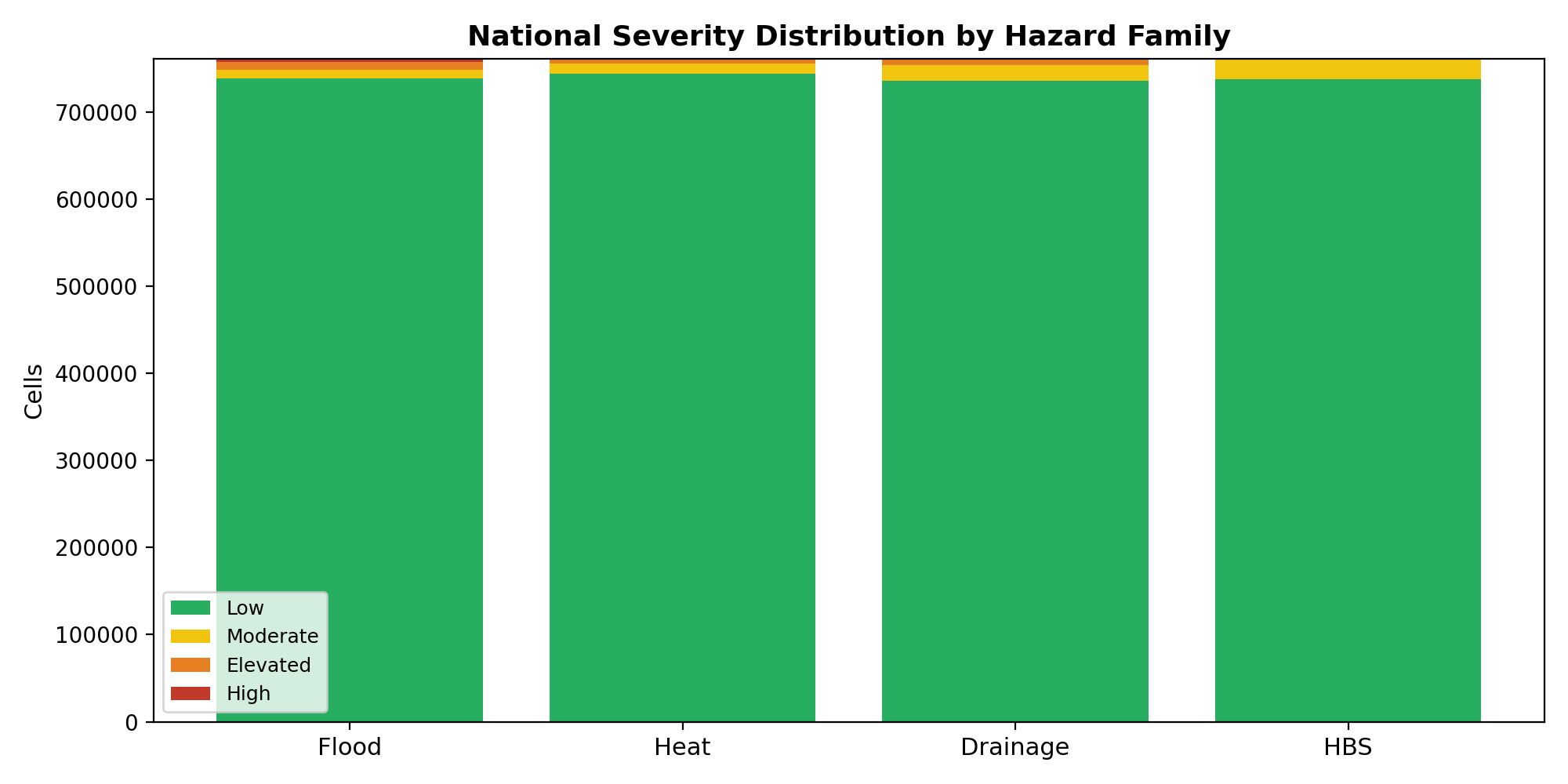}
\caption{National severity distribution by hazard family (761,359 scored cells). Flood produces the most high-severity cells; drainage has no cells above the high threshold.}
\label{fig:severity}
\end{figure}

Figure~\ref{fig:severity} and Table~\ref{tab:severity} present the severity distribution across the three
principal hazard families. Flood exposure produces the largest high-severity cohort
(3,937 cells), followed by heat exposure proxy (1,144 cells).

\begin{table}[H]
\centering
\caption{National Severity Distribution by Hazard Family (761,359 cells)}
\label{tab:severity}
\small
\begin{tabular}{lrrrr}
\toprule
\textbf{Hazard Family} & \textbf{Low} & \textbf{Moderate} & \textbf{Elevated} & \textbf{High} \\
\midrule
Flood & 738,799 & 10,066 & 8,557 & 3,937 \\
Heat & 743,816 & 11,876 & 4,523 & 1,144 \\
Drainage & 735,871 & 17,625 & 7,863 & 0 \\
HBS (Compound) & 737,543 & 23,677 & 139 & 0 \\
\bottomrule
\end{tabular}
\end{table}

For flood susceptibility proxy, 3,937 cells score at high severity, with an additional
8,557 at elevated severity---together accounting for 12,494 cells (1.64\% of the
grid). For heat exposure proxy, 1,144 cells score at high severity, with 4,523 elevated.
The hazard burden distribution reflects the composite: 23,677 moderate cells
and 139 elevated cells, concentrated in coastal urban areas.

% ──────────────────────────────────────────────────────────────────────────────
\subsection{State-Level Exposure Rankings}

\begin{figure}[H]
\centering
\includegraphics[width=\textwidth]{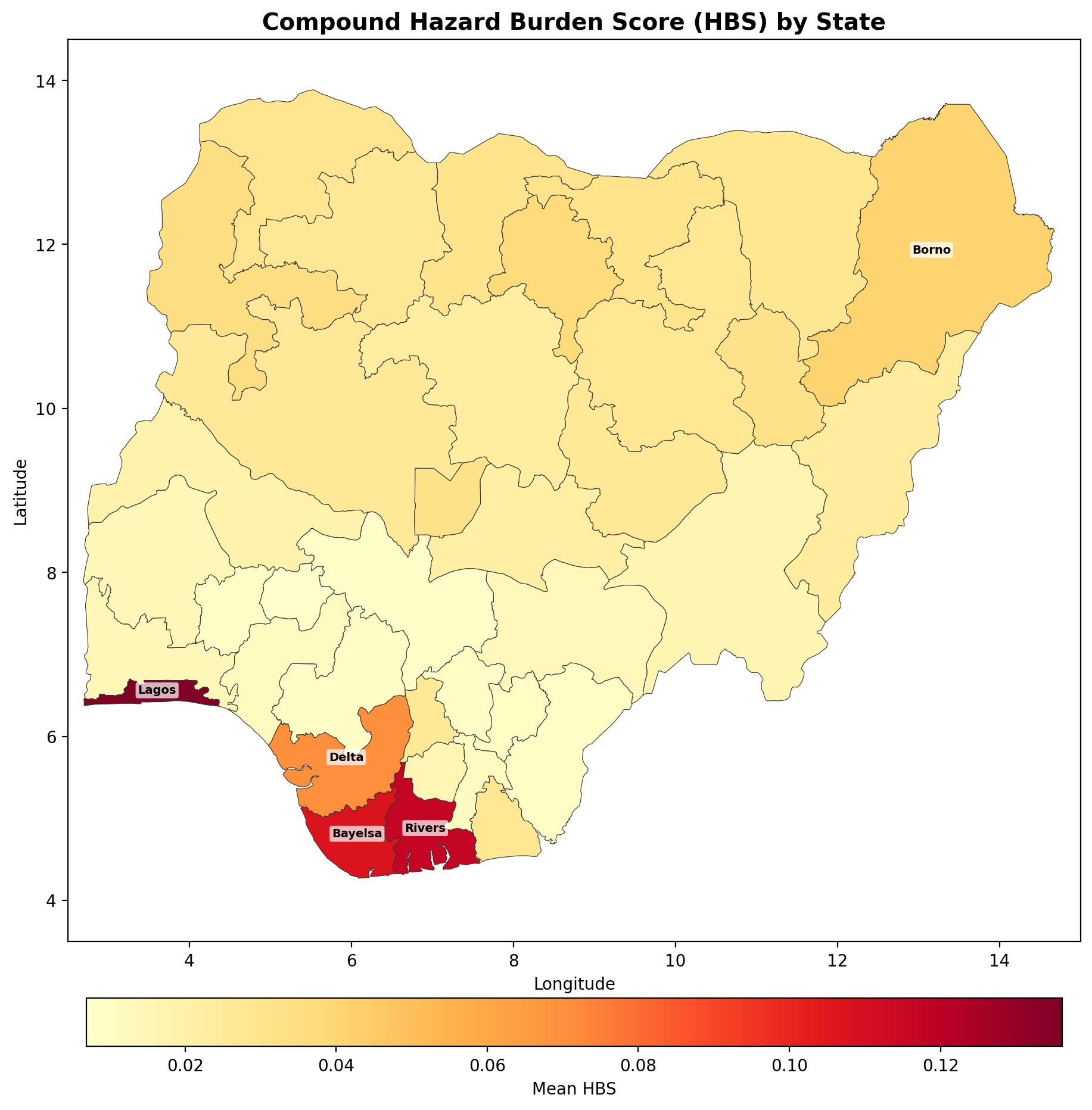}
\caption{Choropleth map of Compound Hazard Burden Score (HBS) by state. Lagos, Rivers, and Bayelsa exhibit the highest mean HBS, concentrated along the southern coastal/deltaic belt. Northern states show lower compound burden but elevated heat exposure (see Figure~\ref{fig:map_multi_hazard}).}
\label{fig:map_state_hbs}
\end{figure}

\begin{figure}[H]
\centering
\includegraphics[width=\textwidth]{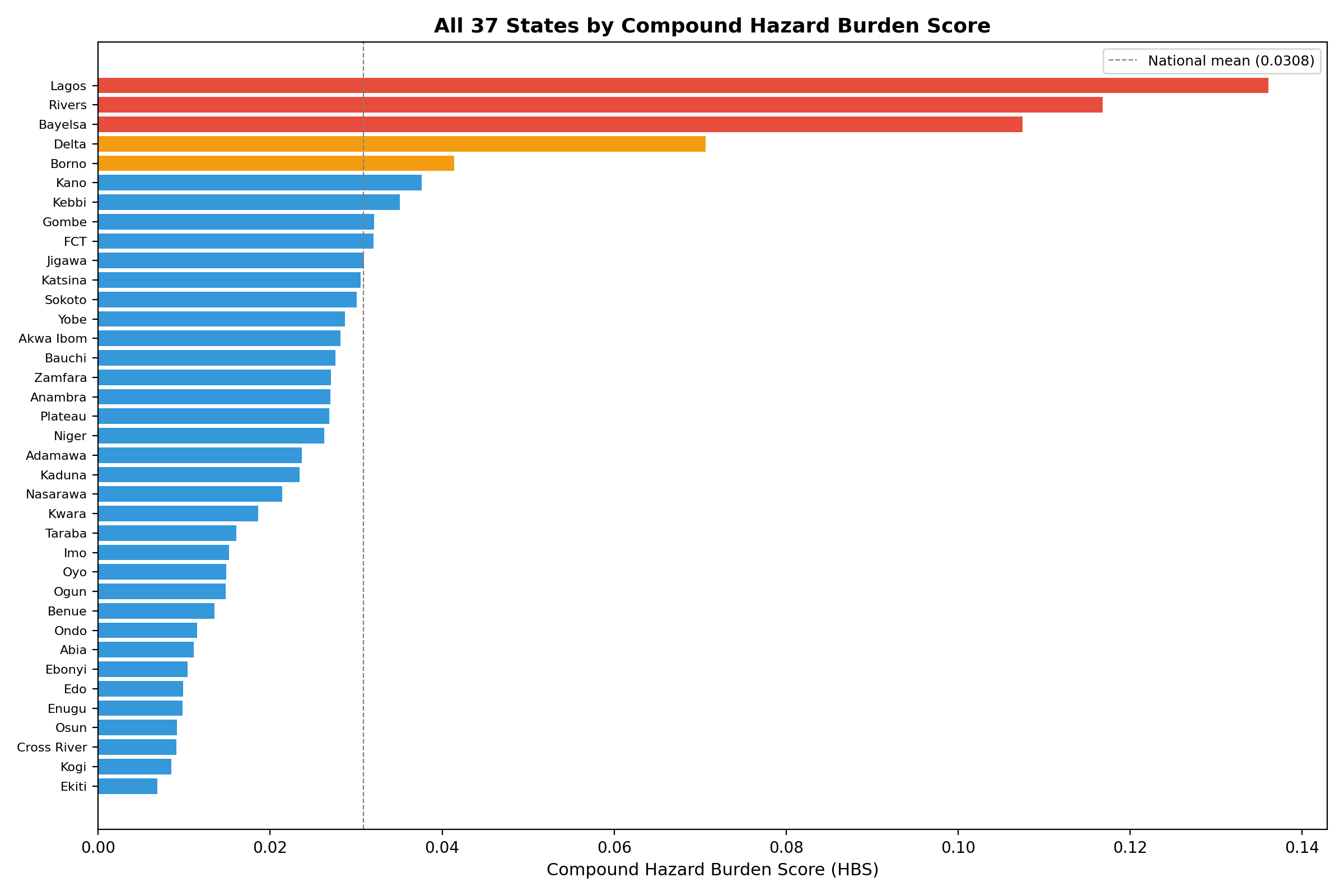}
\caption{All 37 Nigerian states ranked by Compound Hazard Burden Score (HBS). Red bars indicate the highest-burden southern coastal/deltaic states; blue bars indicate lower-burden states.}
\label{fig:state_hbs}
\end{figure}

Figures~\ref{fig:map_state_hbs} and~\ref{fig:state_hbs} and Table~\ref{tab:state_hazard} rank all 37 states by Compound Hazard Burden Score (HBS).
Lagos leads with 0.136, followed by Rivers (0.117) and Bayelsa (0.108). The choropleth map (Figure~\ref{fig:map_state_hbs}) reveals a clear spatial concentration of hazard burden along the southern coastal belt.

\begin{table}[H]
\centering
\caption{Top 15 States by Compound Hazard Burden Score}
\label{tab:state_hazard}
\small
\begin{tabular}{lrrrrrrr}
\toprule
\textbf{State} & \textbf{HBS} & \textbf{Flood} & \textbf{Heat} & \textbf{Drain.} & \textbf{Pop (M)} & \textbf{Health} & \textbf{Schools} \\
\midrule
Lagos & 0.136 & 0.153 & 0.159 & 0.118 & 26.4 & 4,613 & 30,673 \\
Rivers & 0.117 & 0.151 & 0.075 & 0.133 & 10.2 & 952 & 5,306 \\
Bayelsa & 0.108 & 0.157 & 0.039 & 0.134 & 2.6 & 382 & 2,157 \\
Delta & 0.071 & 0.095 & 0.043 & 0.082 & 6.2 & 912 & 6,744 \\
Borno & 0.041 & 0.023 & 0.089 & 0.023 & 6.4 & 884 & 2,561 \\
Kano & 0.038 & 0.009 & 0.105 & 0.012 & 17.8 & 1,816 & 14,216 \\
Kebbi & 0.035 & 0.015 & 0.090 & 0.008 & 4.7 & 1,091 & 4,122 \\
Gombe & 0.032 & 0.008 & 0.092 & 0.005 & 3.4 & 775 & 4,470 \\
FCT & 0.032 & 0.001 & 0.087 & 0.026 & 8.6 & 398 & 1,634 \\
Jigawa & 0.031 & 0.004 & 0.094 & 0.005 & 6.1 & 734 & 4,867 \\
Katsina & 0.031 & 0.002 & 0.096 & 0.005 & 9.0 & 2,220 & 6,948 \\
Sokoto & 0.030 & 0.003 & 0.094 & 0.004 & 5.4 & 914 & 4,541 \\
Yobe & 0.029 & 0.002 & 0.091 & 0.002 & 3.6 & 594 & 1,831 \\
Akwa Ibom & 0.028 & 0.035 & 0.030 & 0.025 & 6.2 & 869 & 4,126 \\
Bauchi & 0.028 & 0.001 & 0.090 & 0.002 & 7.4 & 1,335 & 6,044 \\
\bottomrule
\end{tabular}
\end{table}

\begin{figure}[H]
\centering
\includegraphics[width=\textwidth]{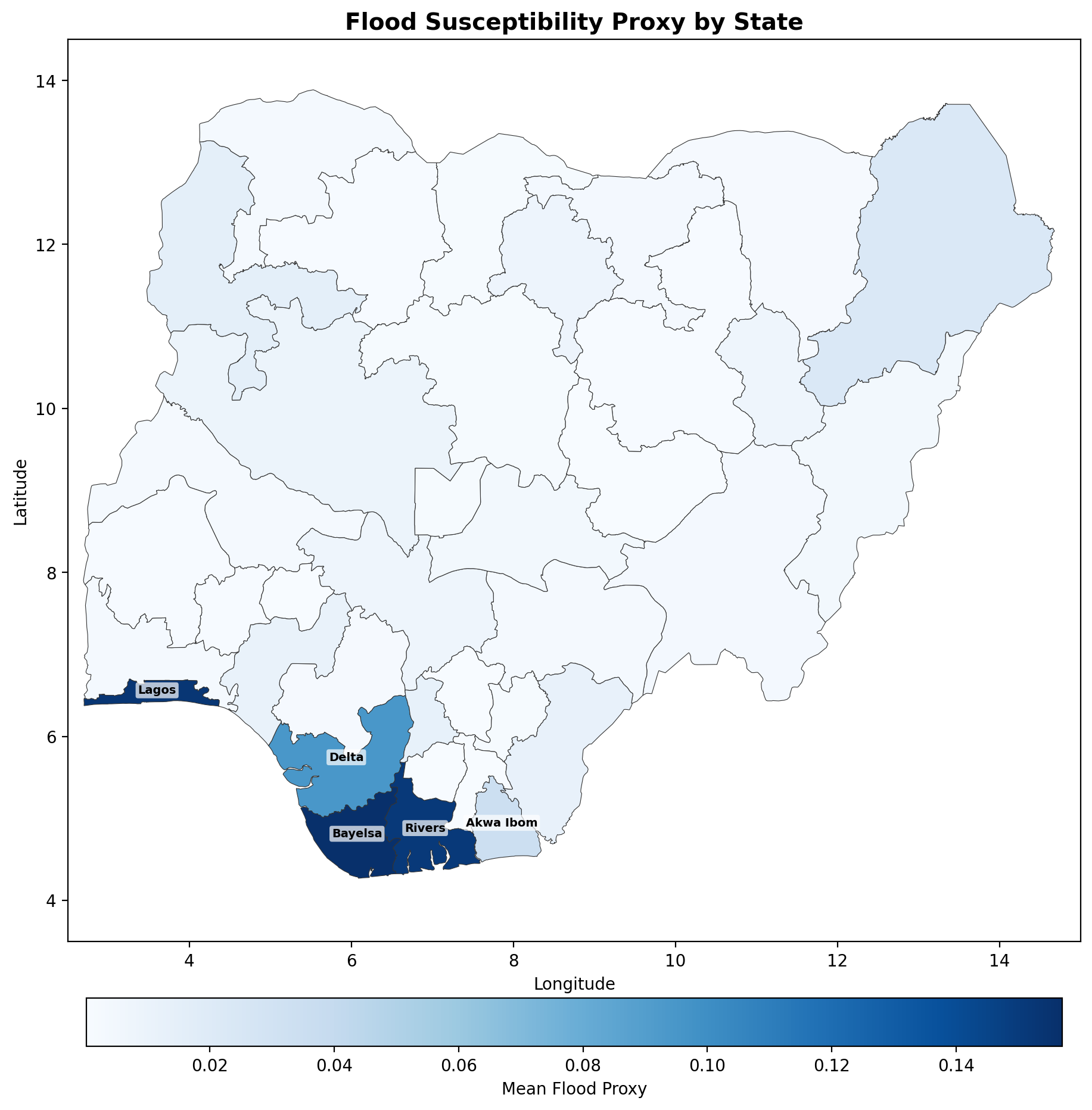}
\caption{Flood susceptibility proxy by state. The Niger Delta states (Bayelsa, Rivers, Delta) show the highest flood proxy values due to extensive water and wetland land-cover fractions.}
\label{fig:map_flood}
\end{figure}

\begin{figure}[H]
\centering
\includegraphics[width=\textwidth]{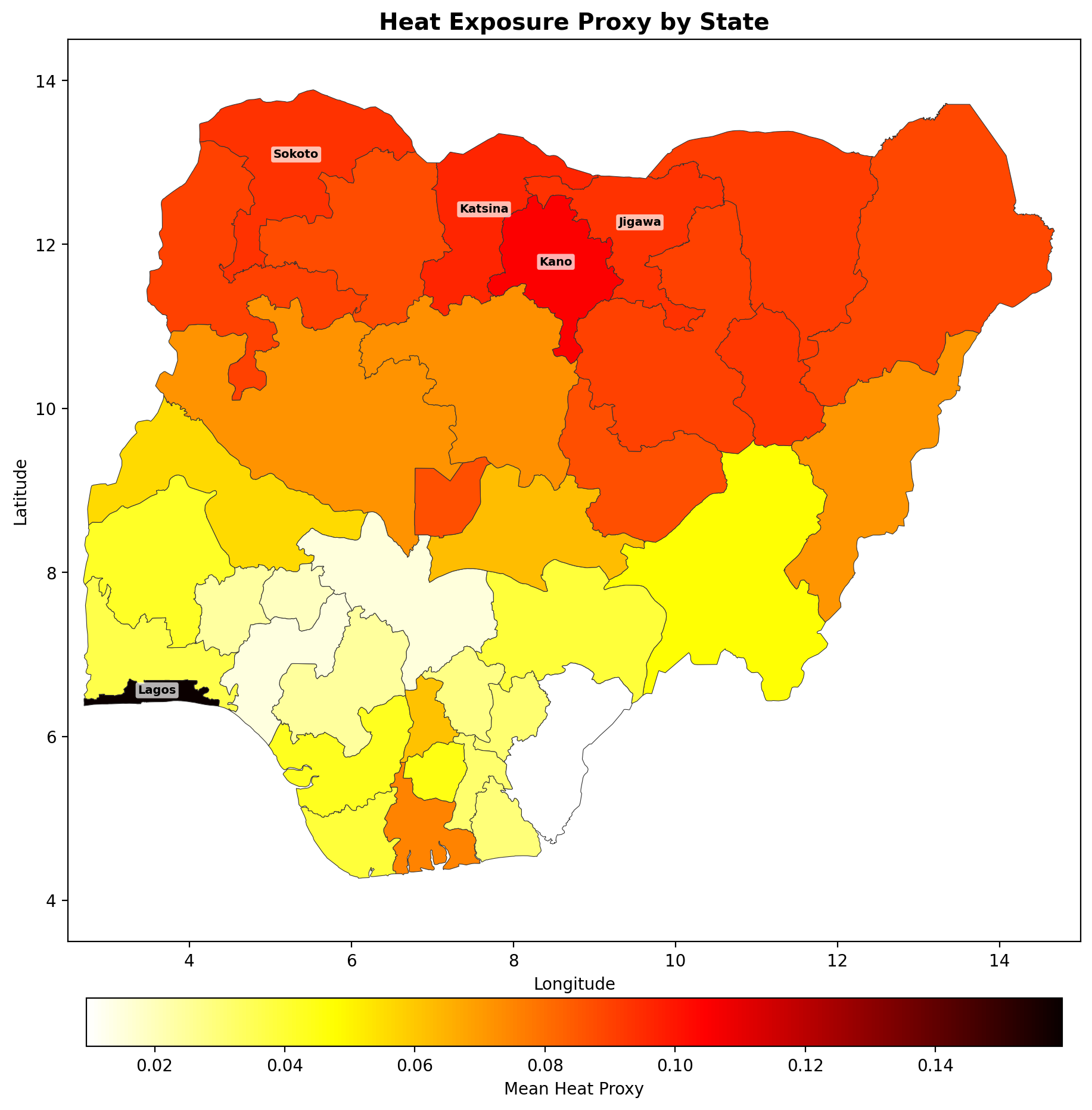}
\caption{Heat exposure proxy by state. Northern states (Borno, Yobe, Kano) exhibit the highest heat proxy values driven by high built-up share, low tree cover, and elevated nightlight radiance. The north--south heat gradient is the inverse of the flood gradient.}
\label{fig:map_heat}
\end{figure}

\begin{figure}[H]
\centering
\includegraphics[width=\textwidth]{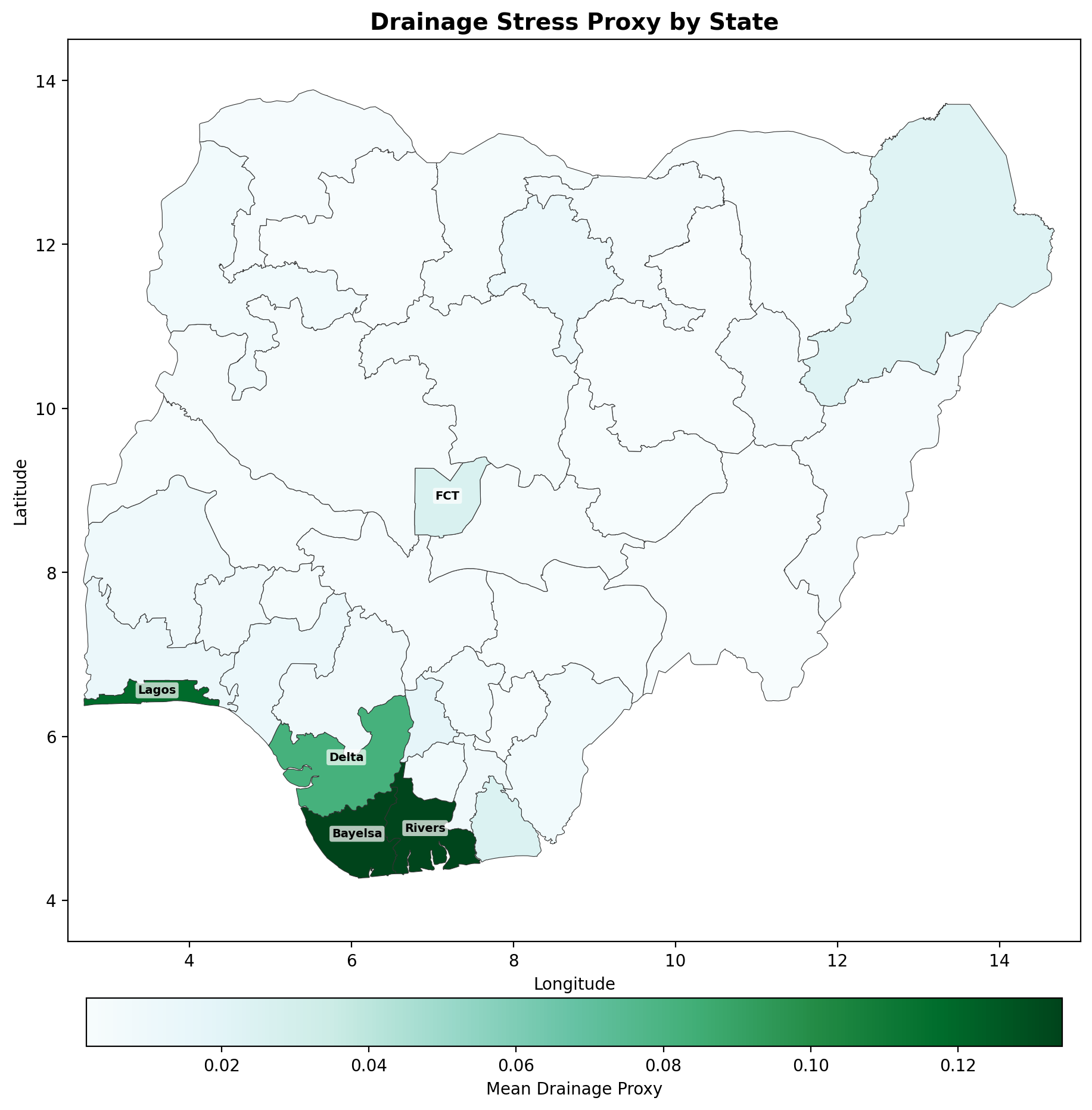}
\caption{Drainage stress proxy by state. Highest values concentrate in the coastal/deltaic zone where wetland and water fractions compound with built-up surfaces.}
\label{fig:map_drainage}
\end{figure}

A clear geographic pattern emerges (Figure~\ref{fig:map_multi_hazard}): the top four states are all in the southern
coastal and deltaic zones, where flood and drainage hazards dominate (Figure~\ref{fig:map_flood}). From rank 5
onward, the North East and North West zones appear, where heat exposure proxy is the
primary driver (Kano: 0.105, Katsina: 0.096, Jigawa: 0.094; see Figure~\ref{fig:map_heat}) while flood susceptibility proxy
is comparatively low. The drainage stress proxy (Figure~\ref{fig:map_drainage}) follows a similar southern concentration.

% ──────────────────────────────────────────────────────────────────────────────
\subsection{LGA-Level Exposure Rankings}

\begin{figure}[H]
\centering
\includegraphics[width=\textwidth]{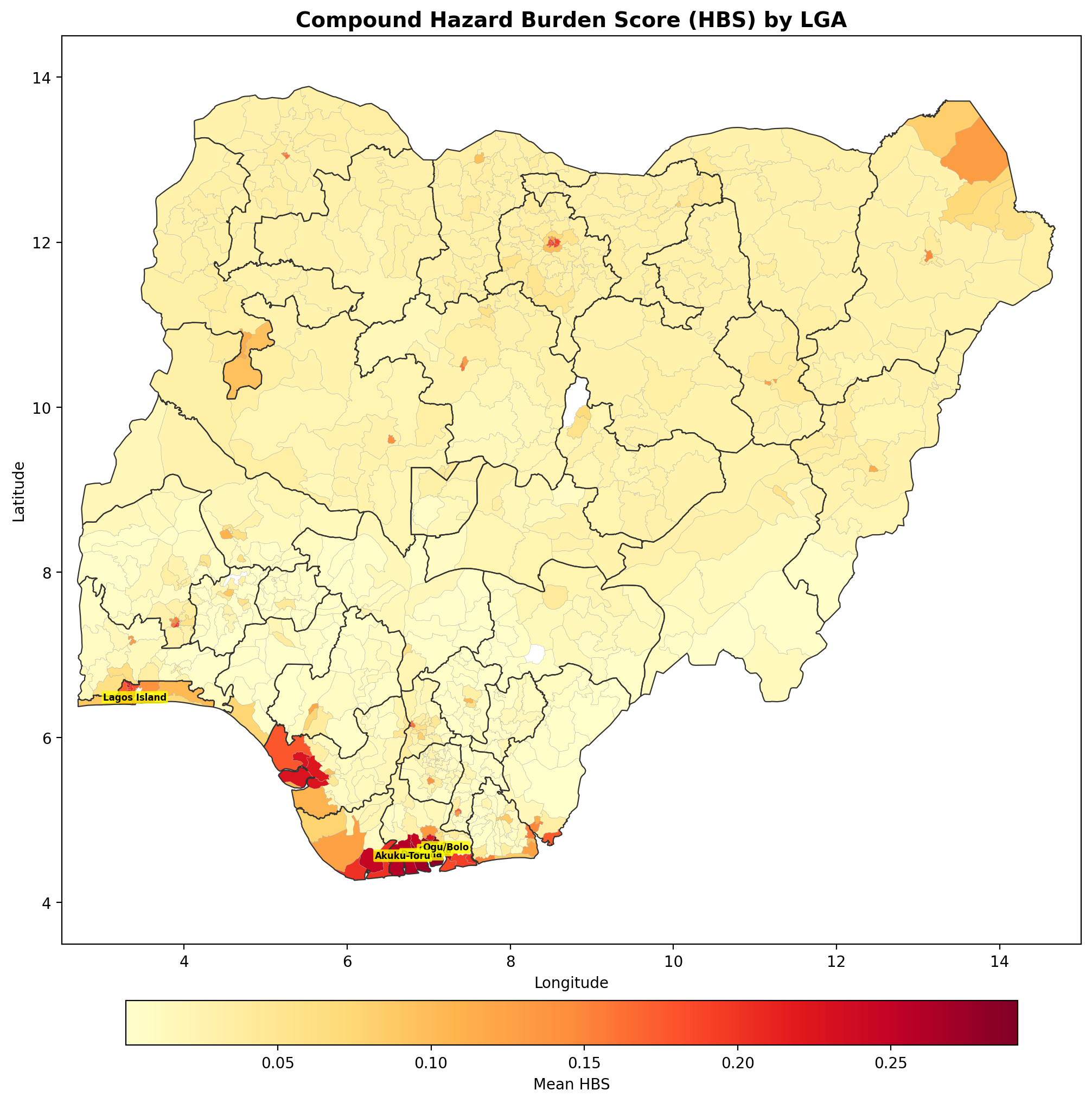}
\caption{Compound Hazard Burden Score (HBS) at LGA level (774 LGAs) with state boundaries overlaid. Sub-state variation is visible: within Lagos State, island and mainland LGAs show markedly different HBS profiles.}
\label{fig:map_lga_hbs}
\end{figure}

Figure~\ref{fig:map_lga_hbs} reveals substantial sub-state variation in hazard burden. Table~\ref{tab:lga_top20} presents the top 20 LGAs by Compound Hazard Burden Score.

\begin{table}[H]
\centering
\caption{Top 20 LGAs by Compound Hazard Burden Score}
\label{tab:lga_top20}
\small
\begin{tabular}{rlrlrrrr}
\toprule
\textbf{Rank} & \textbf{State} & \textbf{LGA} & \textbf{Cells} & \textbf{Pop (M)} & \textbf{HBS} & \textbf{Flood} & \textbf{Heat} \\
\midrule
1 & Lagos & Lagos Island & 13 & 0.15 & 0.291 & 0.188 & 0.460 \\
2 & Rivers & Okrika & 631 & 0.85 & 0.287 & 0.403 & 0.129 \\
3 & Rivers & Degema & 616 & 0.32 & 0.275 & 0.400 & 0.093 \\
4 & Rivers & Ogu/Bolo & 163 & 0.33 & 0.272 & 0.398 & 0.120 \\
5 & Rivers & Akuku-Toru & 1,209 & 0.52 & 0.258 & 0.365 & 0.091 \\
6 & Rivers & Port Harcourt & 61 & 0.62 & 0.252 & 0.158 & 0.390 \\
7 & Lagos & Apapa & 63 & 0.51 & 0.251 & 0.237 & 0.327 \\
8 & Lagos & Lagos Mainland & 37 & 0.72 & 0.250 & 0.163 & 0.416 \\
9 & Bayelsa & Nembe & 687 & 0.19 & 0.248 & 0.338 & 0.085 \\
10 & Rivers & Asari-Toru & 236 & 0.47 & 0.248 & 0.345 & 0.080 \\
11 & Lagos & Shomolu & 15 & 0.65 & 0.235 & 0.013 & 0.554 \\
12 & Lagos & Mushin & 28 & 1.23 & 0.231 & 0.000 & 0.574 \\
13 & Lagos & Agege & 18 & 0.71 & 0.230 & 0.000 & 0.570 \\
14 & Rivers & Port-Harcourt & 58 & 0.62 & 0.228 & 0.141 & 0.326 \\
15 & Delta & Warri South West & 1,110 & 0.10 & 0.227 & 0.324 & 0.093 \\
16 & Lagos & Ajeromi-Ifelodun & 18 & 1.25 & 0.227 & 0.002 & 0.563 \\
17 & Lagos & Surulere & 32 & 1.24 & 0.225 & 0.000 & 0.559 \\
18 & Delta & Warri South & 448 & 0.53 & 0.223 & 0.316 & 0.097 \\
19 & Lagos & Ifako-Ijaiye & 52 & 1.46 & 0.222 & 0.000 & 0.548 \\
20 & Anambra & Onitsha South & 6 & 0.04 & 0.214 & 0.100 & 0.398 \\
\bottomrule
\end{tabular}
\end{table}

The LGA rankings reveal two distinct profiles: riverine/deltaic LGAs (Okrika, Degema, Ogu/Bolo) driven by flood susceptibility, and dense Lagos mainland LGAs (Mushin, Agege, Shomolu) driven by heat exposure. Lagos Island ranks first overall because it combines both flood and heat hazards in a compact, densely built geography.

% ──────────────────────────────────────────────────────────────────────────────
\subsection{Metro-Level Exposure Comparison}

\begin{figure}[H]
\centering
\includegraphics[width=\textwidth]{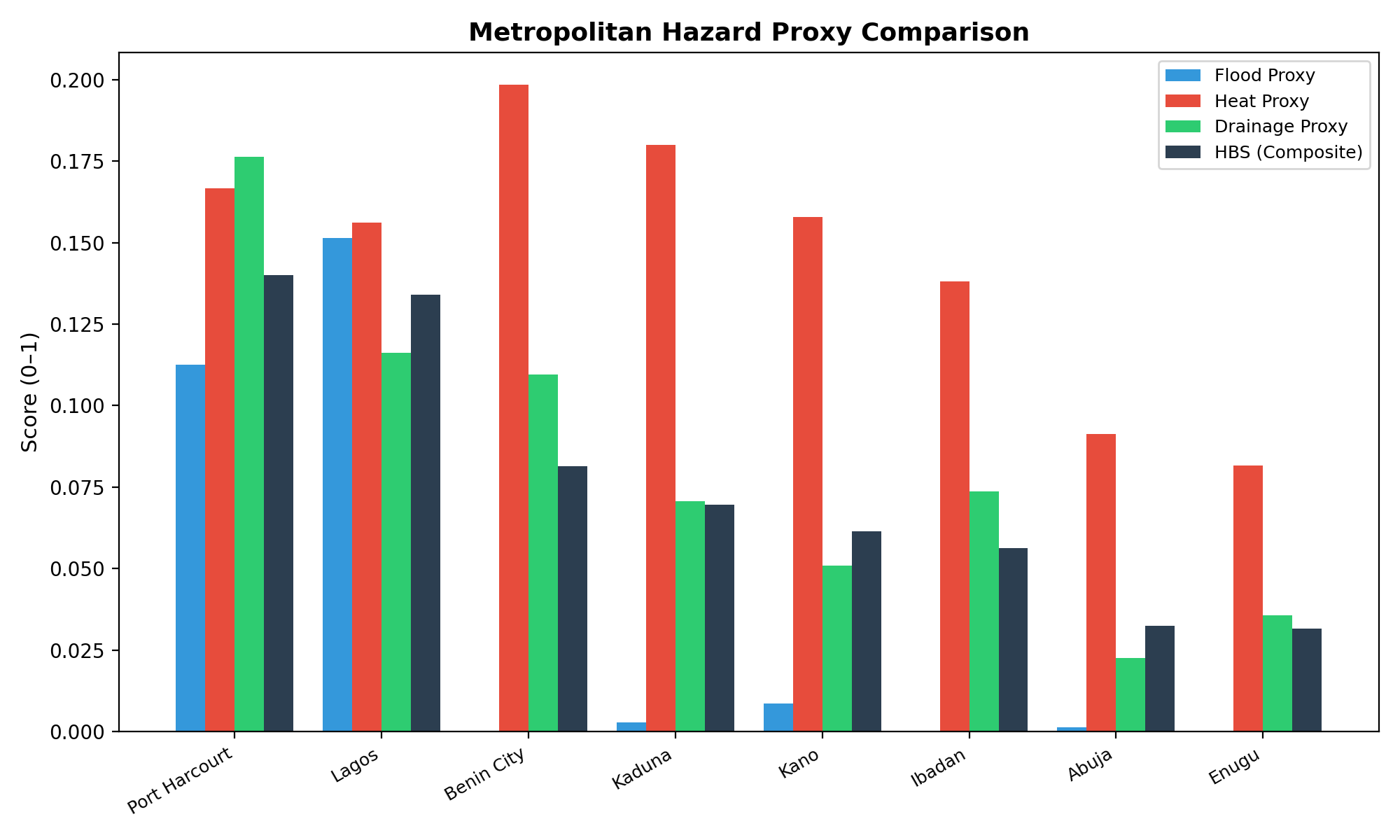}
\caption{Metropolitan hazard proxy comparison across all eight configured metros, decomposed into flood susceptibility, heat exposure, drainage stress, and composite HBS.}
\label{fig:metro_hbs}
\end{figure}

Figure~\ref{fig:metro_hbs} and Table~\ref{tab:metro} present hazard scores for all eight metropolitan areas,
now with nationally computed hazard indices and GRID3 facility context.

\begin{table}[H]
\centering
\caption{Metropolitan Hazard Exposure Comparison (All 8 Metros)}
\label{tab:metro}
\small
\begin{tabular}{lrrrrrrr}
\toprule
\textbf{Metro} & \textbf{Cells} & \textbf{Pop (M)} & \textbf{HBS} & \textbf{Flood} & \textbf{Heat} & \textbf{Drain.} & \textbf{Health} \\
\midrule
Port Harcourt & 750 & 2.7 & 0.140 & 0.113 & 0.167 & 0.176 & 226 \\
Lagos & 3,318 & 14.7 & 0.134 & 0.152 & 0.156 & 0.116 & 2,379 \\
Benin City & 500 & 1.9 & 0.082 & 0.000 & 0.199 & 0.110 & 283 \\
Kaduna & 625 & 1.8 & 0.070 & 0.003 & 0.180 & 0.071 & 109 \\
Kano & 675 & 6.5 & 0.062 & 0.009 & 0.158 & 0.051 & 257 \\
Ibadan & 1,200 & 4.2 & 0.056 & 0.000 & 0.138 & 0.074 & 761 \\
Abuja & 4,500 & 6.0 & 0.032 & 0.001 & 0.091 & 0.023 & 634 \\
Enugu & 600 & 1.9 & 0.032 & 0.000 & 0.082 & 0.036 & 413 \\
\bottomrule
\end{tabular}
\end{table}

Port Harcourt leads the metro comparison with the highest hazard burden
score (0.140), driven by compound flood (0.113), heat (0.167), and drainage
(0.176) exposure---reflecting its coastal, riverine geography. Lagos follows
closely (0.134) with strong flood (0.152) and heat (0.156) components. Benin
City has the highest heat exposure proxy among metros (0.199) but negligible flood
exposure. Kaduna and Kano show heat-dominated hazard profiles typical of the
northern regime. Enugu and Abuja have the lowest Compound Hazard Burden Score (HBS values,
consistent with their inland positions and lower proxy hazard burden under the current model.

% ──────────────────────────────────────────────────────────────────────────────
\subsection{Physical Hazard Hotspots vs Human Exposure Hotspots}
\label{subsec:cell_hotspots}

An important distinction separates physical hazard hotspots from human
exposure hotspots. The cells with the highest physical hazard scores (HBS
$= 0.369$, flood $= 0.650$) are uniformly water-dominated cells with water
share near 1.0 and zero built-up fraction---open water bodies, lagoon surfaces,
and river channels. These represent genuine physical hazard locations but not
human population exposure.

\begin{figure}[H]
\centering
\includegraphics[width=\textwidth]{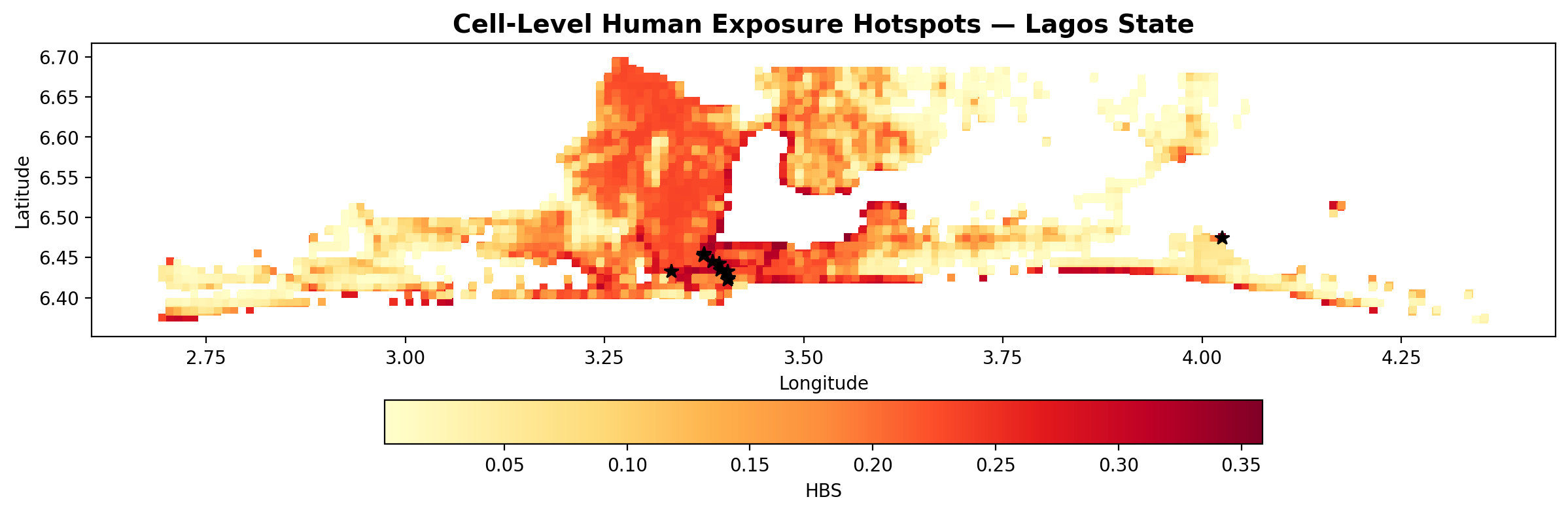}
\caption{Cell-level human exposure hotspots in Lagos State (3,215 cells with population $> 100$ and built-up $> 0.01$). Stars mark the top 10 highest-HBS cells. Dense mainland cores dominate human exposure.}
\label{fig:map_lagos}
\end{figure}

\begin{figure}[H]
\centering
\includegraphics[width=\textwidth]{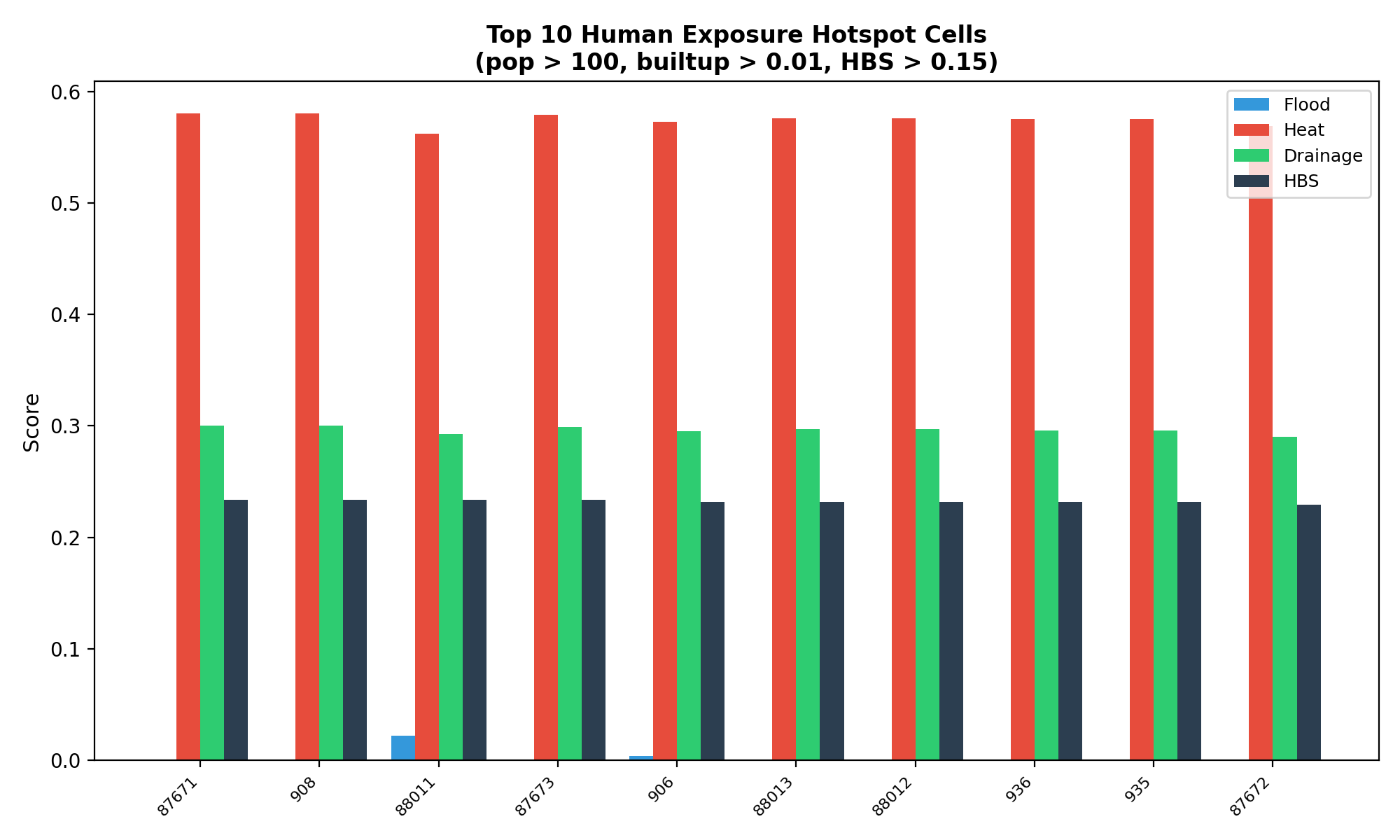}
\caption{Top 10 human exposure hotspot cells (population $> 100$, built-up $> 0.01$, HBS $> 0.15$). All are in or near the Lagos metropolitan core with heat exposure proxies exceeding 0.56.}
\label{fig:hotspots}
\end{figure}

Figures~\ref{fig:hotspots} and~\ref{fig:map_lagos} illustrate the top human exposure hotspots. \textbf{Human exposure hotspots} are identified by filtering for population
$> 100$, built-up share $> 0.01$, and hazard burden score $> 0.15$. The top
human exposure cells are dense urban locations in Lagos with high heat exposure proxy:

\begin{table}[H]
\centering
\caption{Top 10 Human Exposure Hotspots (Population-Filtered)}
\label{tab:human_hotspots}
\small
\begin{tabular}{rlrrrrrr}
\toprule
\textbf{Rank} & \textbf{Cell} & \textbf{AOI} & \textbf{HBS} & \textbf{Heat} & \textbf{Drain.} & \textbf{Pop/km\textsuperscript{2}} & \textbf{Health} \\
\midrule
1 & 87671 & National & 0.234 & 0.580 & 0.300 & 71,292 & 8 \\
2 & 908 & Lagos & 0.234 & 0.580 & 0.300 & 71,292 & 7 \\
3 & 88011 & National & 0.234 & 0.562 & 0.293 & 71,292 & 7 \\
4 & 87673 & National & 0.234 & 0.579 & 0.299 & 71,292 & 7 \\
5 & 906 & Lagos & 0.232 & 0.573 & 0.295 & 71,292 & 7 \\
6 & 88013 & National & 0.232 & 0.576 & 0.297 & 71,292 & 12 \\
7 & 88012 & National & 0.232 & 0.576 & 0.297 & 71,292 & 13 \\
8 & 936 & Lagos & 0.232 & 0.575 & 0.296 & 71,292 & 12 \\
9 & 935 & Lagos & 0.232 & 0.575 & 0.296 & 71,292 & 14 \\
10 & 87672 & National & 0.229 & 0.569 & 0.290 & 71,292 & 8 \\
\bottomrule
\end{tabular}
\end{table}

The top human exposure cells are all in or near the Lagos metropolitan core,
with population densities exceeding 71,000 per km\textsuperscript{2}, heat
stress above 0.56, and drainage stress proxy above 0.29. Unlike the physical hazard
hotspots (pure water cells), these cells have full built-up coverage ($> 0.97$)
and contain health facilities and schools. The dominant hazard here is urban
heat island effect amplified by near-total imperviousness and high population
density.

% ──────────────────────────────────────────────────────────────────────────────
\subsection{Compound Hazard Geography}

\begin{figure}[H]
\centering
\includegraphics[width=\textwidth]{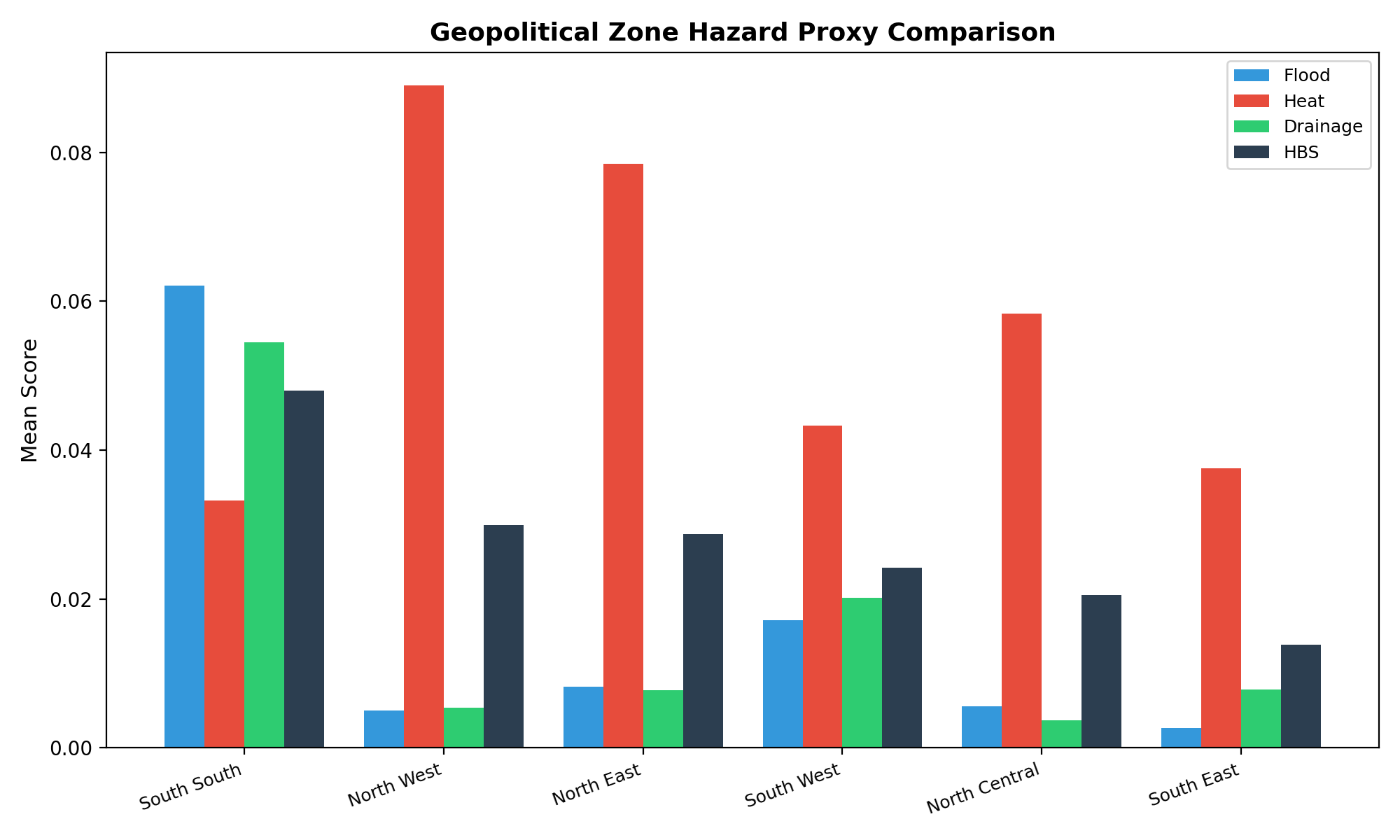}
\caption{Geopolitical zone hazard proxy comparison. The South South zone leads in flood and drainage proxies; northern zones lead in heat exposure proxy.}
\label{fig:zone}
\end{figure}

Figure~\ref{fig:zone} illustrates the zonal pattern. The results reveal two distinct hazard regimes across Nigeria:

\textbf{Southern Coastal/Deltaic Regime.} Lagos, Rivers, Bayelsa, and Delta form
a contiguous zone of compound flood--drainage--heat exposure. These four states
have hazard burden scores of 0.071--0.136, which are 2.5--4.9$\times$ the national
mean. This regime is driven by the intersection of high population density,
lagoonal and deltaic hydrology, and intense urbanization.

\textbf{Northern Arid/Semi-Arid Regime.} Borno, Kano, Katsina, Sokoto, Jigawa,
Yobe, Gombe, Kebbi, Bauchi, and Zamfara form a second regime where heat exposure proxy
is the dominant hazard (0.089--0.105) but flood and drainage exposure are low
(typically $<$ 0.02). Despite lower composite hazard burden scores, these states
contain large populations (Kano alone: 17.8 million) and cover vast territories,
making them significant for national adaptation planning.

% ──────────────────────────────────────────────────────────────────────────────
\subsection{Corridor Exposure Context}

Corridor objects---contiguous clusters of active cells (built-up $> 0.1$ and nightlight $> 1$) identified by queen-adjacency---provide an intermediate geography between LGAs and individual cells. The OpenHamoye grid contains 598 corridor objects spanning 10,682 cells and 35.7 million people. Figure~\ref{fig:map_corridors} maps all corridors coloured by HBS. Table~\ref{tab:corridor_top10} presents the top 10 by hazard burden.

\begin{table}[H]
\centering
\caption{Top 10 Corridor Objects by Compound Hazard Burden Score}
\label{tab:corridor_top10}
\small
\begin{tabular}{rlrlrrrr}
\toprule
\textbf{ID} & \textbf{State} & \textbf{LGA} & \textbf{Cells} & \textbf{HBS} & \textbf{Flood} & \textbf{Heat} & \textbf{Drain.} \\
\midrule
223 & Rivers & Ogu/Bolo & 5 & 0.303 & 0.347 & 0.297 & 0.239 \\
175 & Rivers & Port Harcourt & 5 & 0.291 & 0.246 & 0.364 & 0.283 \\
210 & Rivers & Port Harcourt & 11 & 0.283 & 0.264 & 0.302 & 0.303 \\
234 & Rivers & Asari-Toru & 3 & 0.276 & 0.255 & 0.259 & 0.313 \\
386 & Delta & Warri North & 6 & 0.260 & 0.271 & 0.274 & 0.228 \\
43 & Rivers & Akuku-Toru & 6 & 0.237 & 0.294 & 0.179 & 0.231 \\
147 & Rivers & Okrika & 13 & 0.229 & 0.205 & 0.269 & 0.223 \\
112 & Benue & Makurdi & 8 & 0.227 & 0.226 & 0.264 & 0.195 \\
60 & Rivers & Obio/Akpor & 69 & 0.204 & 0.071 & 0.407 & 0.213 \\
94 & Lagos & Amuwo-Odofin & 4 & 0.203 & 0.304 & 0.136 & 0.131 \\
\bottomrule
\end{tabular}
\end{table}

Rivers State corridors dominate the top 10, with compound flood--drainage--heat profiles. Corridor 60 (Obio/Akpor, Rivers) is the largest high-exposure corridor by population (0.35M). Corridor objects are screening geographies, not official planning-corridor designations.

% ──────────────────────────────────────────────────────────────────────────────
\subsection{Facility Point-Presence Context in Hazard-Exposed Areas}

\begin{figure}[H]
\centering
\includegraphics[width=\textwidth]{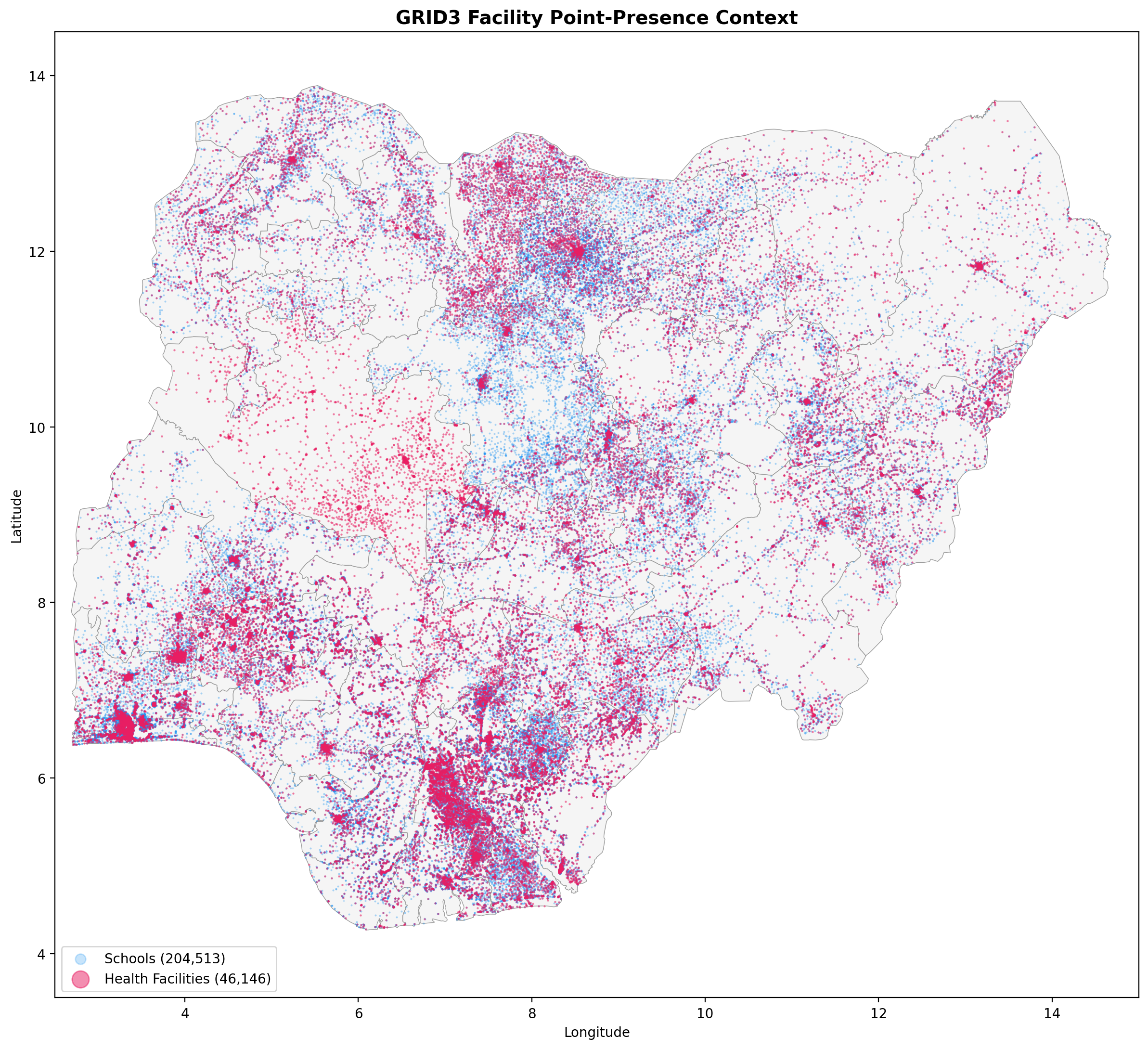}
\caption{GRID3 facility point-presence context: 46,146 health facilities (pink) and 204,513 schools (blue). Facility density varies substantially; absence of a point does not imply absence of service access.}
\label{fig:map_facilities}
\end{figure}

With the complete GRID3 national facility dataset (46,146 health facilities,
204,513 schools; see Figure~\ref{fig:map_facilities}), we can assess facility point-presence context in hazard-exposed
areas. Among the top four hazard states:
\begin{itemize}[leftmargin=1.5em]
    \item \textbf{Lagos} has the largest observed facility point count (4,613 health, 30,673 schools) but faces extreme population pressure.
    \item \textbf{Rivers} has 952 health facilities and 5,306 schools---a lower observed facility point count relative to a population of 10.2 million under high hazard.
    \item \textbf{Bayelsa} has 382 mapped health facility points for 2.6 million people in one of the most flood-susceptible states under the proxy model.
    \item \textbf{Delta} has 912 health facilities and 6,744 schools, moderate relative to its 6.2 million population.
\end{itemize}

\begin{figure}[H]
\centering
\includegraphics[width=\textwidth]{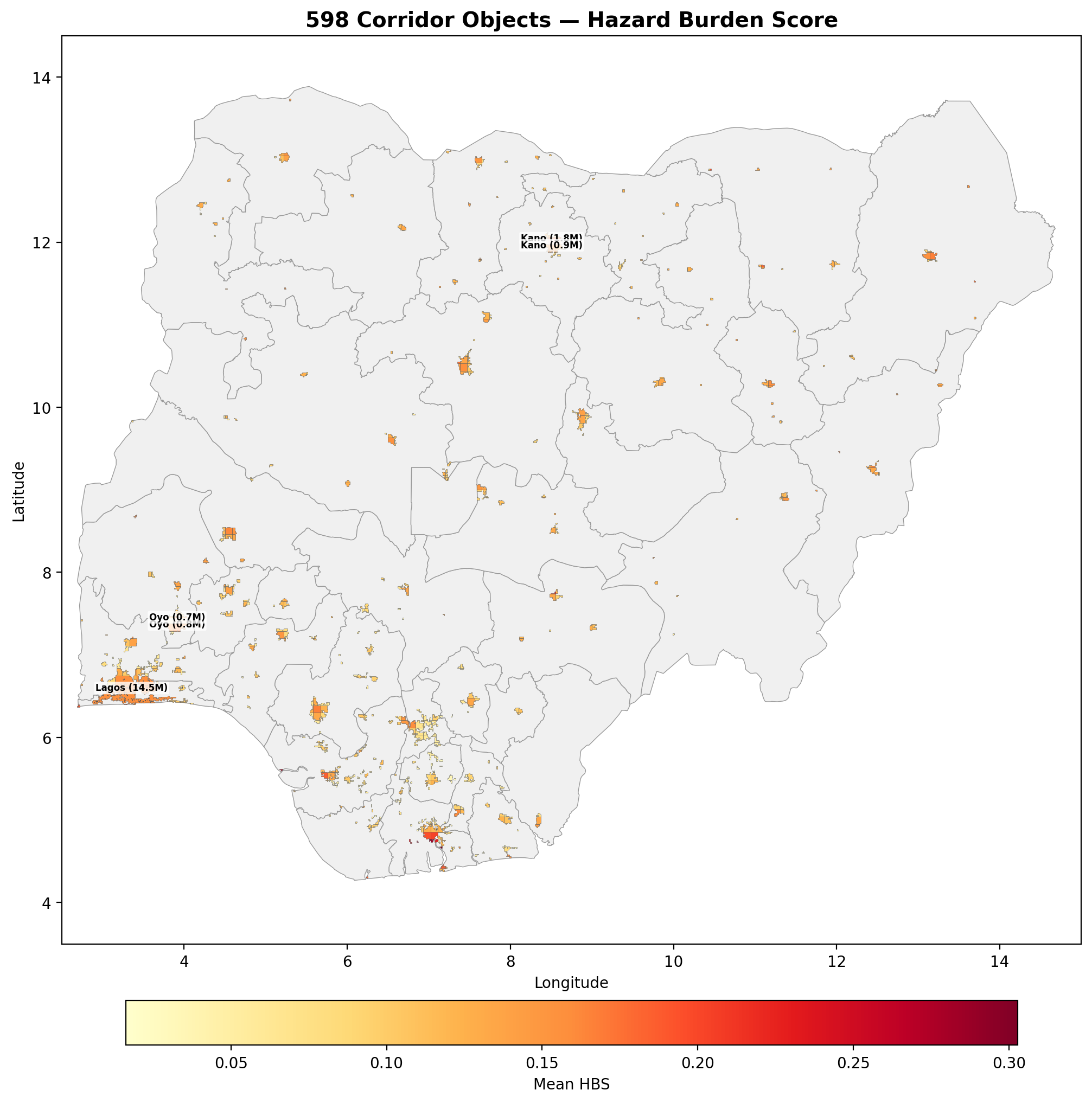}
\caption{598 corridor objects coloured by mean HBS, overlaid on state boundaries. The largest corridors by population are labelled. Coastal corridors in Lagos, Rivers, and Delta carry the highest compound hazard burden.}
\label{fig:map_corridors}
\end{figure}

\begin{figure}[H]
\centering
\includegraphics[width=\textwidth]{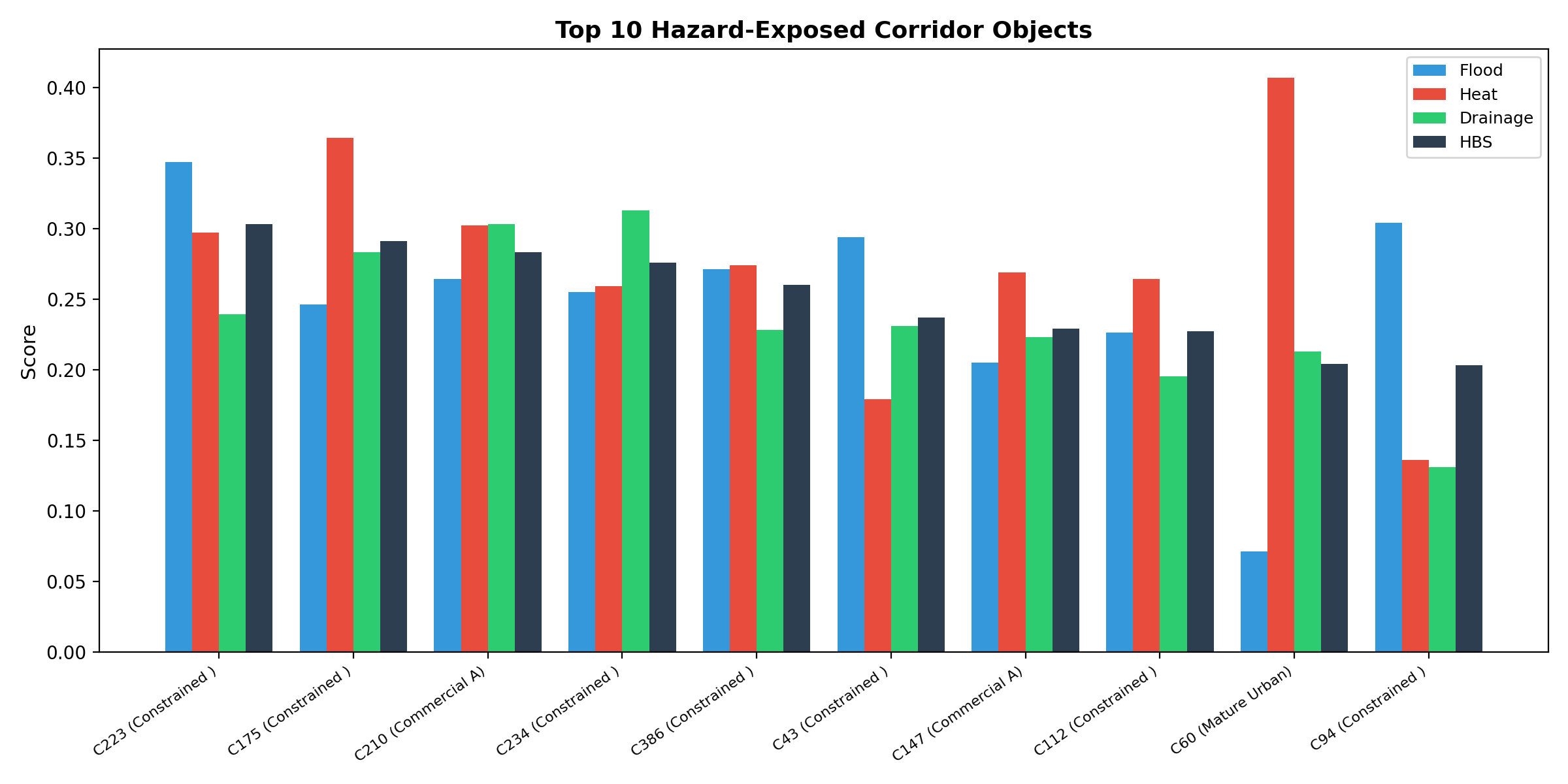}
\caption{Top 10 hazard-exposed corridor objects, decomposed by flood, heat, drainage, and composite HBS. Rivers State corridors dominate compound hazard burden.}
\label{fig:corridors}
\end{figure}

Figures~\ref{fig:corridors} and~\ref{fig:map_corridors} show the top hazard-exposed corridor objects. In metro areas, Kaduna has the weakest facility point-presence context: only 109 health
facilities across 625 hazard-scored cells, despite moderate hazard exposure (HBS
$= 0.070$). Port Harcourt, with the highest metro hazard burden score (0.140), has
226 health facilities---should be interpreted with caution because point counts do not measure facility capacity, quality, or access distance.

% ──────────────────────────────────────────────────────────────────────────────
\subsection{Summary of Key Metrics}

\begin{itemize}
    \item \textbf{761,359 cells} scored nationally (99.82\% coverage)
    \item \textbf{3,937 flood high-severity cells} with 8,557 additional elevated cells
    \item \textbf{1,144 heat high-severity cells} with 4,523 additional elevated cells
    \item \textbf{23,677 moderate hazard burden cells} and 139 elevated
    \item \textbf{Port Harcourt:} highest metro hazard burden score (0.140); \textbf{Lagos:} highest state (0.136)
    \item \textbf{Cell 87671:} top human exposure hotspot (HBS 0.234, heat exposure proxy 0.580, population density 71,292/km\textsuperscript{2})
    \item \textbf{Southern 4 states} dominate compound flood--drainage--heat exposure
    \item \textbf{Northern heat regime} affects 10+ states with heat exposure proxy 0.089--0.105
    \item \textbf{46,146 health facilities} and \textbf{204,513 schools} provide facility point-presence context
\end{itemize}

% ──────────────────────────────────────────────────────────────────────────────
\subsection{Maps}

\begin{figure}[H]
\centering
\includegraphics[width=\textwidth]{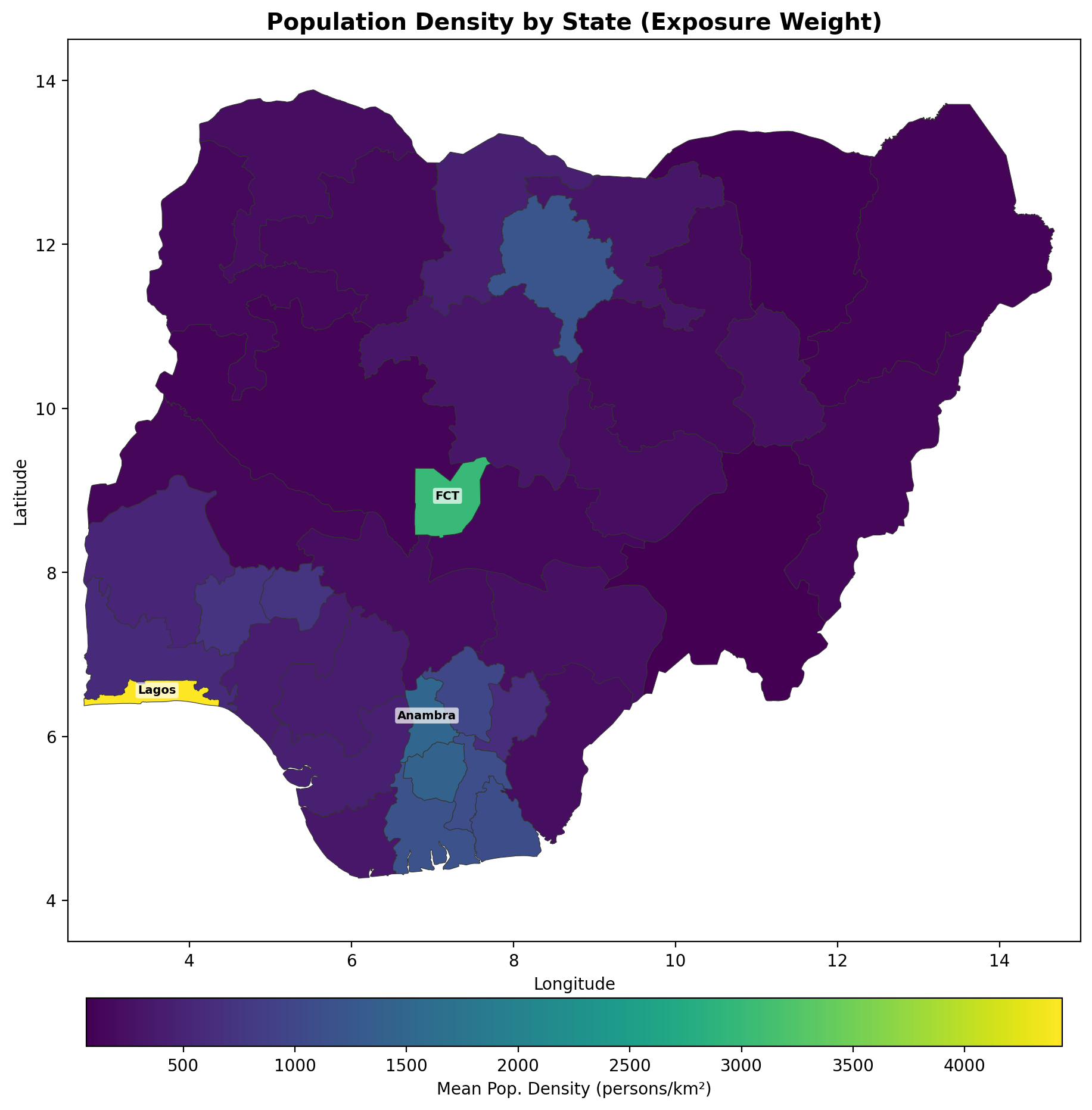}
\caption{Mean population density by state (persons/km\textsuperscript{2}), the primary exposure weight in the HBS framework. Lagos, Anambra, and Imo exhibit the highest densities.}
\label{fig:map_population}
\end{figure}

\begin{figure}[H]
\centering
\includegraphics[width=\textwidth]{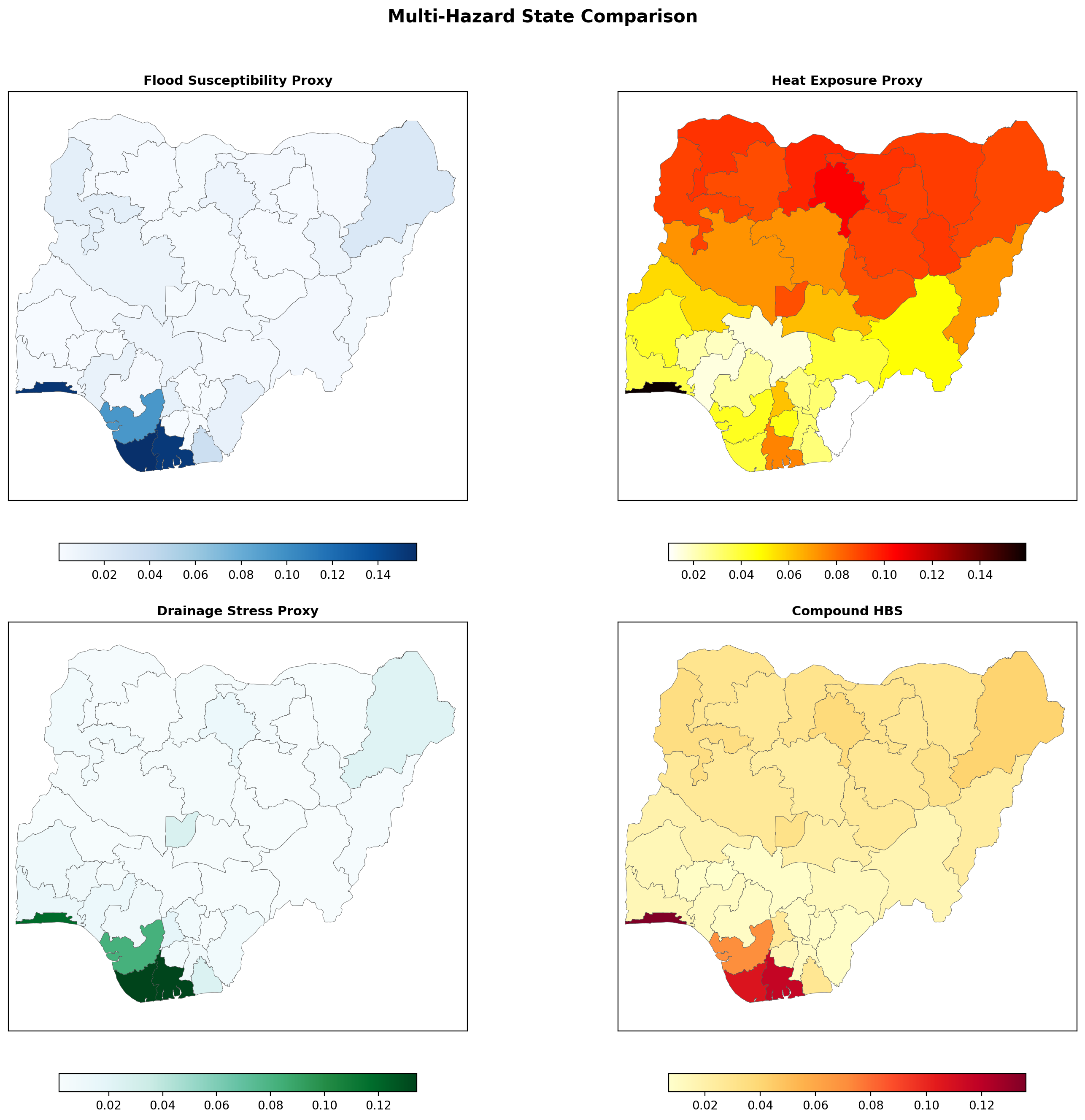}
\caption{Multi-hazard state comparison: flood susceptibility proxy (top-left), heat exposure proxy (top-right), drainage stress proxy (bottom-left), and compound HBS (bottom-right). Two distinct hazard regimes emerge: a southern coastal/deltaic regime dominated by flood--drainage, and a northern arid regime driven by heat exposure.}
\label{fig:map_multi_hazard}
\end{figure}

% ──────────────────────────────────────────────────────────────────────────────
\subsection{Charts}

\begin{figure}[H]
\centering
\includegraphics[width=0.9\textwidth]{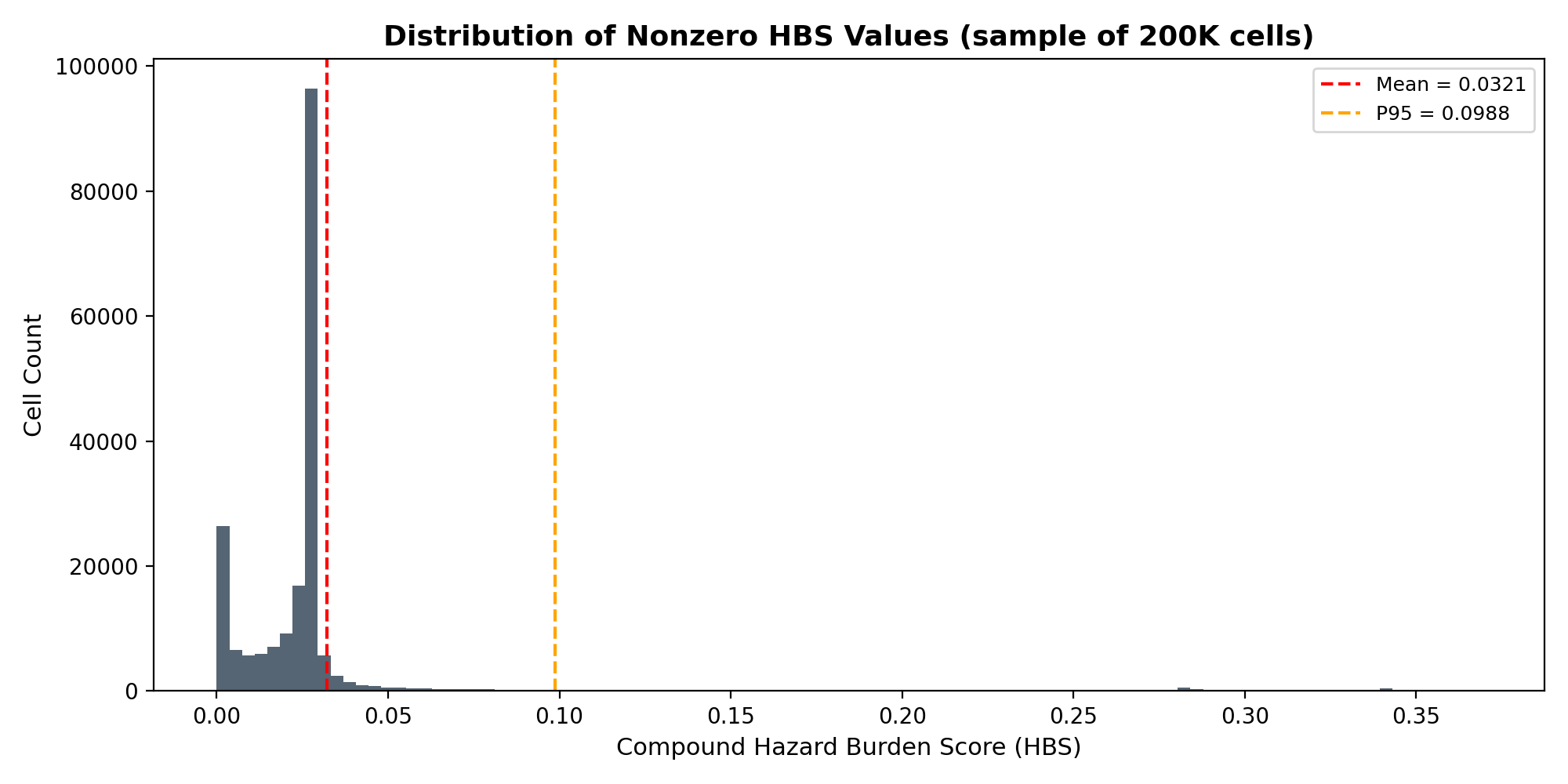}
\caption{Distribution of nonzero Compound Hazard Burden Score values across the national grid (sample of 200,000 cells). The distribution is right-skewed with most cells below 0.05.}
\label{fig:hbs_dist}
\end{figure}

\section{Use Cases for Climate-Risk Intelligence}
\label{sec:use_cases}

The OpenHamoye exposure surface enables five categories of climate-risk intelligence.

\subsection{Use Case 1: Flood Early Warning Prioritization}

States and LGAs with high combined flood proxy scores and high population density
require priority integration into the Nigeria Hydrological Services Agency (NIHSA)
early warning system. Bayelsa (flood proxy 0.398, population 2.57M), Rivers (0.361,
7.99M), and Lagos (0.268, 26.40M) are candidate areas for first-tier early-warning review and field validation.
At the cell level, cells with high built-up share and elevated flood proxy can be flagged
for priority integration into flood early warning and building-permit review
processes.

\subsection{Use Case 2: Urban Heat Mitigation Planning}

Cells with high built-up fractions ($>0.90$) and near-zero tree cover represent
urban heat islands that can be targeted for green infrastructure interventions
(tree planting, green roofs, reflective surfaces). Cell 88012 (built-up 0.992,
tree cover 0.002, building density 3,345/km\textsuperscript{2}) and cell 87671
(built-up 0.999, tree cover 0.0001) are exemplar targets. Municipal authorities
can query the released cell-level tables for all cells exceeding these thresholds within their
jurisdiction.

\subsection{Use Case 3: Infrastructure Investment Targeting}

The infrastructure stress index identifies cells where road density, health facility
access, and amenity coverage are deficient relative to population. Cells with high
density AND high infrastructure stress represent candidate infrastructure-pressure and facility-context concern areas. Benin
City metro (infra stress 0.459, heat 0.199) and Kaduna metro (infra stress 0.383, heat 0.180) are
priority metros for infrastructure investment. The cell-level outputs enable donors and
development finance institutions to identify candidate zones for investment screening and due diligence.

\subsection{Use Case 4: Land-Use Hazard Screening}

Cells with high built-up share coinciding with high flood or drainage proxy scores
can be flagged for land-use review. Lagos State's Physical Planning Authority can
use cell-level hazard-proxy data to screen areas where built-up intensity overlaps
flood-susceptible terrain, informing setback regulations and construction review.
This is screening intelligence, not a substitute for site-level engineering or
hydrological assessment. Temporal built-up change monitoring is future work.

\subsection{Use Case 5: Climate Adaptation Finance Allocation}

The Compound Hazard Burden Score (HBS; Equation~\ref{eq:hbs}) provides a single metric for
ranking states, LGAs, and cells by multi-hazard exposure, supporting screening and prioritization for adaptation-finance review. The Green Climate Fund, Adaptation Fund, and
national budgets can use state and LGA summaries for macro
allocation and cell-level indices for project-level targeting. The South West
zone's high average density (1,176/km\textsuperscript{2}) combined with Lagos's
flood susceptibility proxy (0.268) makes it a candidate high-priority zone for adaptation-finance review.

\subsection{Responsible Use}

OpenHamoye hazard scores are screening intelligence. They identify candidate
locations for prioritization, field validation, engineering review, and local
consultation. They do not replace hydrological modelling, temperature observations,
site-level engineering, public consultation, regulatory assessment, or official
disaster-risk designation.

\section{Limitations, Plausibility Checks, and Future Validation}
\label{sec:validation}

\subsection{Proxy vs.\ Direct Measurement}

The exposure framework relies on land cover proxies (water share, wetland share)
rather than hydrological flood models or observed flood extents. Water share captures
proximity to permanent water bodies but does not model flow dynamics, return periods,
or flood depths. Wetland share indicates waterlogging-prone terrain but conflates
seasonal and permanent wetlands. Infrastructure stress is derived from OSM
completeness, which varies spatially; regions with lower OSM coverage may appear
to have higher stress due to data gaps rather than true infrastructure deficit
\citep{herfort2023evolution}.

\subsection{Temporal Gaps}

WorldPop population estimates are calibrated to 2020 census projections. Copernicus
land cover is from 2019. Google Open Buildings was last updated in 2023. These
temporal misalignments introduce uncertainty, particularly in rapidly growing cities
where built-up extent and population may have changed significantly between data
collection dates. National temporal trend analysis, including multi-month VIIRS trends and multi-epoch built-up change, is future work; population redistribution within cities is not modeled here.

\subsection{National Hazard Coverage}

All hazard indices---flood susceptibility proxy, heat exposure proxy, drainage stress proxy, coastal vulnerability, and Compound Hazard Burden Score (HBS)---are now computed nationally for 761,359 cells (99.82\% of the grid). The hazard scores are derived from nationally available land cover fractions (water, wetland, builtup, tree cover), nightlight intensity, and Copernicus vegetation indices. While these are proxy-based rather than hydrological or climatological model outputs, they provide consistent, nationally comparable exposure signals. The proxy-based approach shows directional concordance with known flood events (Section~\ref{subsec:flood_validation}) and provides a useful screening signal for prioritization, subject to validation and local review. Formal weight sensitivity and confidence-adjusted ranking are future validation steps.

\subsection{Facility Point-Presence Plausibility Check}

The integration of GRID3 facility data (46,146 health facilities, 204,513 schools) enables a new validation dimension: facility point-presence plausibility. Lagos, the state with the highest hazard burden, also has the most health facilities (4,613)---consistent with its higher administrative capacity and urban infrastructure. Bayelsa, with the highest flood susceptibility proxy, has only 382 health facilities---consistent with its documented service delivery challenges. These patterns provide contextual plausibility for combining hazard burden with facility point-presence information, but they do not validate service accessibility or adequacy.

\subsection{Plausibility Against Known Hazard Geographies}
\label{subsec:flood_validation}

The 2012 and 2022 Nigeria flood events affected states that rank highest in our
flood proxy analysis: Bayelsa, Rivers, Delta, Kogi, and Niger
\citep{nkwunonwo2016flooding}. Several historically flood-affected states, including Bayelsa, Rivers, and Delta, also show elevated flood susceptibility proxy values in the state results (Table~\ref{tab:state_hazard}). Lagos's lagoon flooding in 2023--2024 is consistent with its high
water share (0.208). This provides directional plausibility, but it is not a formal event-overlay validation or accuracy assessment.

\subsection{Population Grid Uncertainty}

WorldPop constrained estimates redistribute census totals using covariates
(settlement extent, land cover, accessibility). In areas with poor covariate
data or outdated census baselines, cell-level populations may be misallocated
\citep{tatem2017worldpop}. The extreme density values at the LGA level (e.g.,
Abuja Municipal 95,128/km\textsuperscript{2}) reflect WorldPop's allocation of
large administrative populations to small built-up areas within those LGAs,
which may overconcentrate population in the grid.

\subsection{Building Density as Housing Proxy}

Google Open Buildings counts all detected structures, including commercial and
industrial buildings, not only residential. Housing pressure---defined as
population per building---therefore understates true overcrowding in areas with
many non-residential structures and overstates it in purely residential zones.

\section{Discussion}
\label{sec:discussion}

\subsection{What the Analysis Reveals}

This study produces three headline findings. First, Nigeria's population--climate
exposure is spatially concentrated: the densest 5\% of cells (those above the
p95 threshold of 939/km\textsuperscript{2}) contain a disproportionate share of
the national population and face compounding hazards from impervious surfaces,
infrastructure stress, and in coastal zones, water body proximity.

Second, flood susceptibility proxy is concentrated in the South South zone (Niger Delta) and
Lagos, but the nature of exposure differs. In Bayelsa and Rivers, wetland share
dominates, indicating riverine and deltaic flooding. In Lagos, water share
dominates, reflecting lagoonal and coastal inundation. These distinct exposure
profiles require different adaptation strategies: drainage and mangrove
restoration in the delta; sea walls, flood barriers, and setback enforcement in
Lagos.

Third, cells with high built-up intensity coinciding with elevated flood or drainage proxy scores represent locations where existing settlement is exposed to hazard. Temporal monitoring of built-up expansion into hazard terrain requires multi-epoch built-up change data, which is future work for the OpenHamoye platform. The current static proxy surface identifies candidate locations for land-use screening and field review.

\subsection{Within-State Inequality and Planning Implications}

The 31$\times$ ratio between Abuja Municipal's density and FCT's state average
illustrates why state-level metrics are insufficient for climate adaptation.
National Adaptation Plans (NAPs) that allocate resources based on state averages
will systematically underserve the densest LGAs and cells. The OpenHamoye
framework enables sub-state targeting by providing cell-level exposure data that
can be aggregated to any administrative boundary.

\subsection{Generalizability}

The framework is designed for continental scaling because the main source families (WorldPop,
Copernicus, VIIRS, Google Open Buildings, OSM) have Africa-wide or global availability. The
OpenHamoye grid system, exposure indices, and pipelines are parameterised for any
country. Replication requires country-specific boundary preparation, pipeline materialization, quality checks, and local validation. The open release of
all code and data through the OpenHamoye platform (research@hamoye.org) is
intended to catalyze this scaling.

\subsection{Comparison with Existing Work}

Prior population--hazard analyses in Nigeria \citep{adelekan2010vulnerability,
nkwunonwo2016flooding} have been limited to single cities or single hazards.
Continental risk assessments \citep{trigg2016credibility} operate at coarser
resolution ($\sim$90\,m flood extent but aggregated to large administrative units).
The OpenHamoye framework bridges this gap by providing cell-level, multi-hazard
exposure data nationally.

\subsection{Policy Relevance}

Nigeria's National Adaptation Plan, the National Climate Change Policy, and the
National Disaster Risk Management Framework all require sub-national exposure
data that this study provides. The cell-level outputs enable integration with
existing planning tools: urban masterplans can query exposure for specific zones;
disaster management agencies can identify priority evacuation routes; and
development finance institutions can screen candidate climate-resilient infrastructure
investments at the kilometre scale.

\section{Conclusion}
\label{sec:conclusion}

This paper presents a reproducible, multi-hazard proxy framework and applies it to a nationally
consistent, cell-level population-climate exposure analysis for Nigeria, covering 761,359
hazard-scored kilometre-scale cells (99.82\% of the 762,751-cell analytical grid) across all 37
states. We combine core hazard-input families with population, building, facility, and context
layers into a multi-dimensional exposure surface that captures flood susceptibility, heat
exposure, drainage stress, coastal vulnerability, a Compound Hazard Burden Score (HBS), and
facility point-presence context from 46,146 health facilities and 204,513 schools.

Our key findings are:

\begin{enumerate}
    \item \textbf{Lagos leads the state hazard-proxy ranking} with an HBS of 0.136---nearly
          5$\times$ the national mean---combining flood (0.153), heat (0.159), and drainage
          (0.118) proxy exposure. Rivers (0.117) and Bayelsa (0.108) follow.

    \item \textbf{Two broad national hazard regimes} are visible
          (Figure~\ref{fig:map_multi_hazard}): a southern coastal and deltaic regime (Lagos,
          Rivers, Bayelsa, Delta) dominated by compound flood-drainage-heat exposure, and a
          northern arid and semi-arid regime where the heat-exposure proxy (0.089--0.105) is the
          primary driver.

    \item \textbf{Port Harcourt is the most hazard-exposed metro} under the proxy model (HBS
          0.140), with the highest drainage-stress proxy among all metros (0.176); Lagos follows
          at 0.134. All eight configured metros have nationally computed hazard-proxy scores.

    \item \textbf{Physical hazard-proxy hotspots differ from human exposure hotspots.}
          Water-dominated cells score highest on physical hazard (HBS 0.369) but contain no
          built-up settlement. Population-filtered exposure concentrates in dense Lagos urban
          cores (cell~87671: HBS 0.234, heat proxy 0.580, WorldPop density
          71,292/km\textsuperscript{2}).

    \item \textbf{Facility point-presence context} shows that Bayelsa has 382 mapped health
          facility points for a modelled 2.6 million people in one of the most flood-susceptible
          states. These are point counts only; access, capacity, staffing, and service quality
          require additional analysis.
\end{enumerate}

All outputs are proxy-based screening signals: they do not measure observed flood depth or return
period, land-surface temperature, drainage engineering capacity, coastal inundation, facility
access or service adequacy, or official disaster-risk designation. Future work should incorporate
hydrological flood models, land-surface temperature, DEM and slope, rainfall intensity, drainage
networks, travel-time facility access, and temporal validation, and should extend the framework
to additional data-scarce African contexts.

\section{Data and Code Availability}
\label{sec:availability}

Public-safe derived tables, methodology notes, and index definitions are made available through
the project GitHub repository: \url{https://github.com/RichardRe2/Hamoye/tree/main/research}.
Third-party source datasets --- including WorldPop, Copernicus and ESA WorldCover, NASA VIIRS
Black Marble, Google Open Buildings, GRID3, OpenStreetMap, Overture Maps Foundation, and
administrative-boundary datasets --- remain governed by their original licences and are not
redistributed unless permitted. The repository contains derived outputs and reproducibility
materials sufficient to inspect the HBS construction, hazard-proxy definitions, aggregation
logic, and public tables (including the internal implementation field name corresponding to the
Compound Hazard Burden Score). Questions regarding data access, reproducibility, or future API
availability should be directed to \texttt{research@hamoye.org}.

\medskip
\noindent All hazard outputs are proxy-based screening signals. They do not measure observed
flood depth, flood return period, land-surface temperature, heat mortality, drainage engineering
capacity, coastal inundation, facility access, service adequacy, or official disaster-risk
designation.

\section*{Acknowledgments}

This work was developed as part of the OpenHamoye initiative. The analysis uses open or publicly
accessible datasets from WorldPop, Copernicus / ESA, NASA, Google Research, GRID3, OpenStreetMap
contributors, the Overture Maps Foundation, and administrative-boundary providers. Errors and
interpretations are the author's responsibility.

\medskip
\noindent\textbf{Correspondence:} \texttt{research@hamoye.org}

% ── References ────────────────────────────────────────────────────────────────
\newpage
\bibliographystyle{apalike}
\bibliography{references}

\end{document}